\documentclass[conference,compsoc]{IEEEtran}
\IEEEoverridecommandlockouts
\usepackage{graphicx}
\usepackage{algorithm}
\usepackage{algpseudocode}
\usepackage{amsmath}
\usepackage{amsthm}
\usepackage{amsfonts}
\usepackage{stfloats}
\usepackage{url}
\usepackage{xspace}
\usepackage{multirow}
\usepackage{booktabs}
\usepackage{mathtools}
\usepackage{caption}
\usepackage{hyperref} 
\usepackage{color}

\usepackage{multirow}
\usepackage{bbding}
\usepackage{colortbl}
\usepackage{textcomp}
\usepackage{enumerate}
\usepackage{tcolorbox}
\usepackage{pifont}
\usepackage{cite}
\usepackage{amssymb}
\usepackage[numbers,sort&compress]{natbib}
\usepackage{enumitem}
\setlist[itemize]{leftmargin=*}
\usepackage{tabularx}
\usepackage{array}
\newcolumntype{C}[1]{>{\centering\arraybackslash}p{#1}}
\newcolumntype{Y}{>{\centering\arraybackslash}X}
\renewcommand{\arraystretch}{1.05}
\setlist[itemize]{leftmargin=*}
\usepackage{xcolor}
\hypersetup{
  colorlinks,
  linkcolor={blue!70!green},
  citecolor={green!70!blue},
  urlcolor={orange!70!red}
}
\usepackage{hyperref}
\makeatletter
\def\UrlAlphabet{\do\a\do\b\do\c\do\d\do\e\do\f\do\g\do\h\do\i\do\j
      \do\k\do\l\do\m\do\n\do\o\do\p\do\q\do\r\do\s\do\t
      \do\u\do\v\do\w\do\x\do\y\do\z\do\A\do\B\do\C\do\D
      \do\E\do\F\do\G\do\H\do\I\do\J\do\K\do\L\do\M\do\N
      \do\O\do\P\do\Q\do\R\do\S\do\T\do\U\do\V\do\W\do\X
      \do\Y\do\Z}
\def\UrlDigits{\do\1\do\2\do\3\do\4\do\5\do\6\do\7\do\8\do\9\do\0}
\g@addto@macro{\UrlBreaks}{\UrlOrds}
\g@addto@macro{\UrlBreaks}{\UrlAlphabet}
\g@addto@macro{\UrlBreaks}{\UrlDigits}
\makeatother

\definecolor{mygray}{gray}{.9}

\newcommand{\ie}{\textit{i.e.}\xspace}
\newcommand{\eg}{\textit{e.g.}\xspace}
\newcommand{\iid}{\textit{i.i.d.}\xspace}
\newcommand{\mypara}[1]{\smallskip\noindent\textbf{#1.} \xspace}
\newcommand{\Patchwork}{Patchwork\xspace}
\newcommand{\FSVC}{FSVC\xspace}
\newcommand{\DwtDct}{DWT-DCT\xspace}
\newcommand{\SVDChang}{SVD-Chang\xspace}

\newcommand{\AudioSeal}{AudioSeal\xspace}
\newcommand{\VoiceMark}{VoiceMark\xspace}
\newcommand{\HiDDeN}{HiDDeN\xspace}
\newcommand{\TrustMark}{TrustMark\xspace}

\newcommand{\IC}{\ensuremath{\mathsf{IC}}\xspace}

\definecolor{revision}{RGB}{0,0,255}
\definecolor{new content}{RGB}{0,255,0}
\definecolor{myblue}{HTML}{608EC8}
\definecolor{myred}{HTML}{D9222E}
\definecolor{mygrey}{HTML}{999999}
\usepackage{makecell}
\usepackage{etoolbox}
\makeatletter
\patchcmd{\hyper@makecurrent}{\ifx\Hy@param\Hy@chapterstring
        \let\Hy@param\Hy@chapapp
    \fi
}{\iftoggle{inappendix}{\@checkappendixparam
    {chapter}\@checkappendixparam
    {section}\@checkappendixparam
    {subsection}\@checkappendixparam
    {subsubsection}\@checkappendixparam
    {paragraph}\@checkappendixparam
    {subparagraph}}{}}{}{\errmessage{failed to patch}}
\newcommand*{\@checkappendixparam}[1]{\def\@checkappendixparamtmp{#1}\ifx\Hy@param\@checkappendixparamtmp
        \let\Hy@param\Hy@appendixstring
    \fi
}
\makeatletter
\newtoggle{inappendix}
\togglefalse{inappendix}
\apptocmd{\appendix}{\toggletrue{inappendix}}{}{\errmessage{failed to patch}}
\usepackage{oplotsymbl}

\newtcolorbox{rqanswerbox}{
    breakable,
    colback=gray!8,
    colframe=gray!45,
    boxrule=0.4pt,
    arc=1pt,
    left=4pt,
    right=4pt,
    top=4pt,
    bottom=4pt
}

\newcommand{\appref}[1]{\hyperref[#1]{Appendix~\ref*{#1}}}

\definecolor{revision}{RGB}{0,0,255}

\newcommand{\revstart}{\begin{color}{revision}}
\newcommand{\revend}{\end{color}}
\newenvironment{DIFnomarkup}{}{}

\newcommand{\cifrag}[1]{\ensuremath{#1^{\mathrlap{\dagger}}}}
\tcbuselibrary{breakable} 

\begin{document}

\date{}

\title{Bit Accuracy is not Enough: Revisiting User Capacity of Multi-bit Watermarks}

\author{
\IEEEauthorblockN{
Xiao Ren\textsuperscript{1},
Zhikun Zhang\textsuperscript{1,*}\thanks{\textsuperscript{*}Zhikun Zhang is the corresponding author.},
Linkang Du\textsuperscript{2},
Yunjun Gao\textsuperscript{1},
Min Chen\textsuperscript{3}
}
\IEEEauthorblockA{
\textsuperscript{1}Zhejiang University \\
\textsuperscript{2}Xi'an Jiaotong University \quad
\textsuperscript{3}Vrije Universiteit Amsterdam\\
\{renx, zhikun, gaoyj\}@zju.edu.cn\\
linkangd@xjtu.edu.cn \quad m.chen2@vu.nl
}
}

\maketitle

\begin{abstract}

As generative AI systems become widely used, reliable identity attribution is increasingly important for protecting dataset copyright, safeguarding model ownership, and tracing AI-generated content.
Multi-bit watermarks provide a practical mechanism for these purposes by embedding identity-bearing watermark payloads into datasets, models, or content.
When a single watermark scheme is deployed to serve many users, it becomes essential to know how many distinct identities it can reliably distinguish.
However, existing evaluations primarily report bit‑level metrics, such as bit accuracy, and do not determine either the appropriate encoding strategy for reliably mapping identities to watermark payloads or the user capacity limit.
While enumerating all feasible mapping strategies can determine this scale, it becomes computationally prohibitive for long watermark payloads.

To fill this gap, we introduce \textit{identity capacity} (\ensuremath{\mathsf{IC}}), a deployment-oriented metric that quantifies the maximum number of distinct identities that a multi-bit watermark reliably supports under a target transmission condition, together with a search-based method that explores feasible mapping schemes to estimate \ensuremath{\mathsf{IC}}.
To ensure this search is practical for long payloads, we further propose a metric-informed initialization strategy to identify the search starting point by leveraging auxiliary information from bit-level metrics.
The initialization strategy improves the efficiency of \ensuremath{\mathsf{IC}} estimation by more than $100\times$ compared to enumeration.
Using \ensuremath{\mathsf{IC}} as an evaluation metric, we systematically re-evaluate eight representative audio and image watermarking methods across various mapping schemes and transmission channel conditions.
The results reveal that average bit accuracy cannot reliably reflect the practical capacity supported by a multi-bit watermark, and longer payload lengths do not necessarily translate into more deployable distinct identities.
Overall, the proposed \ensuremath{\mathsf{IC}} metric and the estimation method bridge the gap between bit-level metrics and practical deployment, providing actionable guidance for reliable identity attribution.

\end{abstract}

\section{Introduction}

\begin{figure*}
    \centering
    \includegraphics[width=1.0\linewidth]{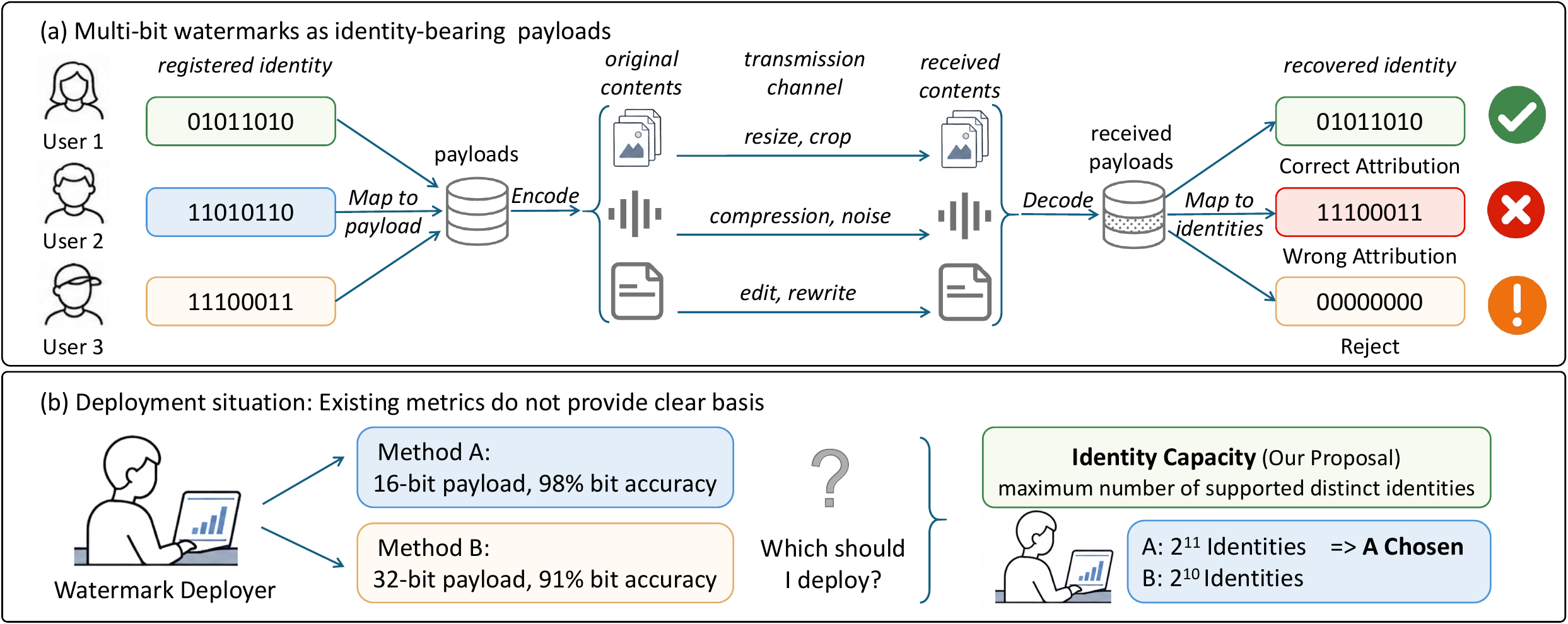}
    \caption{Overview of identity-bearing watermark deployment and the limitations of current evaluation metrics. \textbf{(a)} The end-to-end identity attribution pipeline: a registered identity is mapped to a codeword, embedded into an artifact, transmitted through a channel, and finally recovered and mapped back to an identity. \textbf{(b)} The limitation of existing bit-level metrics. These metrics fail to reflect the number of identities a system can reliably support under a prescribed failure budget.
    }
    \label{fig:identity_capacity_overview}
\end{figure*}

As generative AI systems become widely used, establishing the provenance and ownership of datasets and models, along with tracing AI-generated content, has become increasingly important for AI governance~\cite{eu2024aiact,c2pa2026spec}.
These needs arise across multiple stages of the generative AI ecosystem, including protecting dataset copyrights~\cite{yu2021artificial,maini2021dataset}, distinguishing model instances or distribution channels~\cite{uchida2017embedding,chen2019deepmarks,xu2026traceable}, and tracing the origin of AI-generated artifacts~\cite{fernandez2023stable,kirchenbauer2023watermark,dathathri2024scalable,jiang2026watermark}.
Watermarking provides a practical approach to these tasks by embedding recoverable watermarks that can remain detectable after distribution, routine processing, or mild distortion~\cite{petitcolas1999information,cox1997secure,moulin2003information}.

Among these application scenarios, tracing AI-generated content is particularly urgent.
The rapid growth of AI-generated content has made it increasingly important to identify the source of a generated artifact and to preserve public trust in generative AI.
In this setting, merely detecting the presence of a watermark is often insufficient~\cite{jiang2026watermark,c2pa2026spec}.
A verifier may also need to determine the specific user, model, or content source associated with the artifact.
\textit{Multi-bit watermarking} naturally supports this identity-level attribution requirement.
Beyond indicating whether a watermark is present, a multi-bit watermark payload can carry extra information to distinguish among multiple possible sources.

We refer to each distinguishable source as an \textit{identity}, and to the set of identities that a system must distinguish as its \textit{identity registry}.
As illustrated in \autoref{fig:identity_capacity_overview}(a), in such a scenario, each registered identity is mapped to a codeword and embedded into an artifact (\eg, an AI-generated image or audio), which is then transmitted through a potentially distorted channel, recovered, and mapped back to an identity.
We use the term \textit{transmission channel} to refer to any transformations between watermark embedding and verification, such as compression, editing, or additive noise.
Multi-bit watermarking systems have already been adopted in real-world industrial applications. 
For example, 
Google has deployed the SynthID-Image at internet scale, which embeds multi-bit payloads for tracing generated content to different models and users and has watermarked over ten billion images and video frames across its services~\cite{gowal2025synthid}.
Microsoft Azure Neural TTS also supports a multi-bit audio watermark that can identify whether speech is synthesized and which synthetic voice generated it~\cite{microsoft2022ttswatermark,microsoft2026ttstransparency}.

Once a multi-bit watermark is used to serve a large registry, a fundamental deployment question emerges:
Given a watermarking method, a transmission channel, and a target identity-failure budget (\eg, keeping the probability of rejection or misattribution at most 5\%), \textit{how many distinct identities can the system reliably support?}

\mypara{Existing Metrics}
Existing bit-level metrics, such as payload length (PL), bit accuracy (BA), and bit error rate (BER), cannot answer this question.
They can provide useful summaries of watermark-channel behavior, but do not tell a practitioner which method is better suited for identity attribution or which can reliably support a larger identity registry.
As \autoref{fig:identity_capacity_overview}(b) shows, current bit-level metrics do not provide a clear basis for comparing watermarking methods.
The difficulty lies in the complexity of the underlying transmission channel.
In an ideal setting, an $L$-bit payload can support up to $2^L$ distinct identities.
However, transmission channel distortions and decoding errors often reduce the number of reliably distinguishable identities to far below this limit.
Furthermore, bit-level metrics do not fully reflect identity-level attribution performance, and the choice of identity-to-payload mapping can further affect the number of supported identities.

\mypara{Our Proposal}
To bridge this gap, we introduce identity capacity (\ensuremath{\mathsf{IC}}), a deployment-oriented metric that quantifies the maximum number of distinct identities a watermarking method can reliably support under a target transmission condition.
Given a watermarking method, a transmission channel, and an identity-failure budget, \ensuremath{\mathsf{IC}} is defined as the largest identity scale that can be supported while keeping the probability of rejection or misattribution below the prescribed threshold.
Unlike bit-level metrics, \ensuremath{\mathsf{IC}} directly captures the deployable identity scale under the target transmission condition, providing a practical basis for configuring identity registries and content-traceability deployments.
As shown in \autoref{fig:identity_capacity_overview}(b), using \IC, a practitioner can directly compare two watermarking methods by their supported identity scales and decide which method to choose.

Exactly calculating \ensuremath{\mathsf{IC}} would require jointly considering the watermarking method, the transmission channel, and all possible identity-to-payload mappings (\ie, coding schemes).
Because the space of possible identity-to-payload mappings grows combinatorially with the payload length and identity registry size, exhaustive enumeration is infeasible.
We therefore advocate estimating \ensuremath{\mathsf{IC}} through a search over deployable mapping schemes, where each candidate is evaluated end-to-end under the target transmission channel and failure budget.
The largest identity set that satisfies the prescribed reliability requirement is taken as the estimated \ensuremath{\mathsf{IC}}.
However, this search is still costly as the payload length grows.
The number of possible candidates grows rapidly with payload length, and evaluating each one requires executing the complete embedding, transmission, and decoding pipeline, making end-to-end evaluation prohibitive.

To make the search practical, we further introduce a metric-informed initialization strategy that uses existing bit-level metrics as auxiliary information.
Given the average BER measured under the target watermark channel, we use an \iid binary symmetric channel (BSC) to approximate watermark errors.
This model captures the error probability information in the observed BER without requiring measurements of additional error structures.
Although real watermark channels may exhibit position-dependent and correlated errors that are not captured by the idealized channel, the average BER still provides a useful first-order characterization of the overall error level.
Therefore, the BSC model provides a reference for efficiently initializing the search.
We evaluate the candidate mapping schemes under this BSC reference channel and select the largest candidate that satisfies the target failure budget as the initial search point.
Starting from this point, the search evaluates nearby mapping schemes through the complete watermarking pipeline to correct estimation errors and obtain the final estimate of \IC, substantially reducing the number of candidates that require end-to-end validation.

\mypara{Evaluation}
We systematically evaluate eight audio and image watermarking methods using \ensuremath{\mathsf{IC}} across various mappings and channels.
Our results show that bit-level metrics fail to reflect practical identity capacity, and higher bit accuracy or longer payloads do not guarantee larger identity scales.
Furthermore, the choice of mapping significantly impacts achievable \ensuremath{\mathsf{IC}}, proving that identity mapping is an important deployment component.
Finally, our metric-informed initialization substantially reduces the number of end-to-end candidate evaluations required for \IC estimation.
The reduction exceeds $100\times$ in seven out of sixteen of the evaluated settings, while the aggregate reduction across all evaluated method--channel settings is $24.44\times$.

\mypara{Contributions}
Overall, our contributions are fourfold:

\begin{itemize}[leftmargin=*]

\item We introduce identity capacity (\ensuremath{\mathsf{IC}}), a deployment-oriented metric that quantifies the maximum distinct identities reliably supported by a multi-bit watermark under a target transmission condition, extending bit-level metrics to practical identity-scale evaluation.

\item We propose a search-based method for estimating achievable \ensuremath{\mathsf{IC}} through end-to-end validation over feasible mapping schemes.
We further propose a metric-informed initialization strategy that substantially reduces search cost, achieving reductions of over $100\times$ in several evaluated settings while preserving end-to-end verification.

\item We conduct a systematic evaluation on eight audio and image watermarking methods under several different settings.
Our results show that conventional bit-level metrics do not reliably characterize deployable identity scales and that the choice of mapping has a substantial impact on \ensuremath{\mathsf{IC}}.

\item We provide a demonstration webpage~\cite{icestimate} and an extensible toolkit for evaluating \IC~\cite{ictoolkit}.
The webpage enables rapid rough estimation of \IC from bit-level metrics, while the toolkit supports complete end-to-end \IC estimation for different watermarking methods.
This makes \IC evaluation more accessible in practice.

\end{itemize}

\section{Preliminaries}
\label{sec:background}

\subsection{Watermarking for Identity Attribution}
\label{sec:bg_attribution}

Watermarking is a technique designed to embed recoverable information into artifacts while preserving their original utility and perceptual quality~\cite{petitcolas1999information,cox1997secure,moulin2003information}.
It generally relies on an embedder, which injects the watermark, and a decoder or verifier, which extracts evidence after the artifact has undergone distribution or transformation.
Watermarking systems are typically designed around two primary verification objectives: watermark detection and identity attribution.

\mypara{Zero-bit Watermarks}
The first task is \emph{watermark detection}, where the system aims to verify the presence or absence of a watermark within an artifact.
It is typically modeled as a binary classification problem and evaluated using metrics such as the true-positive rate, false-positive rate, or the area under the receiver operating characteristic curve~\cite{sanroman2024audioseal}.
This objective is naturally fulfilled by \emph{zero-bit watermarks}, where the embedder inserts a fixed or key-dependent signal, and the verifier outputs a binary presence decision without extracting a specific message.

\mypara{Multi-bit Watermarks}
A more complex objective is \emph{identity attribution}.
Rather than merely verifying presence, the watermarking method should trace the artifact back to a specific registered entity, typically offering a rejection option when no valid identity is found.
This requires \emph{multi-bit watermarks}, which embed a payload $m\in\{0,1\}^{L}$ chosen from a message space, allowing the decoder to return an estimate $\hat{m}$ that identifies the source.
Identity attribution establishes provenance across various stages of the machine learning lifecycle.
For instance, attributing a dataset copy to its licensed user helps enforce data governance~\cite{yu2021artificial,sablayrolles2020radioactive,maini2021dataset}, while tracing a model instance to a specific customer aids in intellectual property protection~\cite{uchida2017embedding,chen2019deepmarks,xu2026traceable}.
Similarly, in generative applications, attribution mechanisms can trace synthetic media back to the specific model version or user session responsible for its creation~\cite{fernandez2023stable,kirchenbauer2023watermark,dathathri2024scalable,jiang2026watermark}.

Unlike watermark detection, identity attribution requires that the watermarking system reliably distinguish among a potentially large pool of registered entities.
A method might exhibit robust binary detectability yet lack the capacity to support a large number of distinct, reliably decodable identities.
Thus, assessing a watermark's detectability and evaluating its identity capacity are fundamentally distinct evaluation challenges.

\subsection{Multi-bit Watermarks as Identity Carriers}
\label{sec:bg_multibit}

As illustrated in \autoref{fig:identity_capacity_overview}(a), multi-bit watermarking offers a natural mechanism for identity attribution by embedding a recoverable binary payload into an artifact.
Compared with zero-bit watermarks, multi-bit watermarks can carry structured information such as hyperlinks~\cite{tancik2020stegastamp}, owner identifiers~\cite{yoo2023robust}, provenance records~\cite{bui2025trustmark}, or distribution-channel tags~\cite{Liu2025multistage}.

Formally, given an artifact $x$ and a payload $m \in \{0,1\}^{L}$, an embedder generates a watermarked artifact
\begin{equation}
    x_w = \mathsf{Embed}(x,m).
    \label{eq:bg_embed}
\end{equation}
Once the artifact passes through a \textit{transmission channel} $\mathcal{T}$,  the watermark decoder outputs a recovered bit string
\begin{equation}
    \hat{m} = \mathsf{Decode}(\mathcal{T}(x_w)).
    \label{eq:bg_decode}
\end{equation}
We use the term \textit{watermark channel} to refer specifically to the end-to-end effective channel from the embedded payload $m$ to the recovered payload $\hat{m}$.

To use the payload for identity attribution, a watermark deployer assigns each registered identity to a distinct codeword. 
Let 
\begin{equation}
    \mathcal{C} = \{c_1,\ldots,c_M\}, 
    \qquad 
    c_i \in \{0,1\}^{L},
    \label{eq:bg_codebook}
\end{equation}
denote a registered codebook containing $M$ identity-bearing codewords. 
To attribute an artifact to identity $i$, the system embeds its corresponding codeword $c_i$. 
During verification, the watermark decoder extracts the payload $\hat{m}$, and an identity decoder maps this payload to either a registered identity $\hat{i}$ or a rejection symbol $\bot$.

In this work, we restrict our focus to \emph{closed-set attribution}. 
Under this setting, the verifier has access to the registered codebook, and the ground-truth identity is assumed to reside within the registry. 
An attribution attempt is deemed unsuccessful if the verifier either rejects the artifact or outputs an incorrect registered identity. 
Conversely, open-set attribution requires modeling artifacts linked to unregistered identities or uncoordinated payloads.
Although this is a valuable extension, it also introduces the need to model false acceptances for such cases.
We leave this extension to future work and focus on the centrally managed closed-set setting.

\subsection{Existing Evaluation Metrics}
\label{sec:bg_metrics}

Existing evaluations of multi-bit watermarking methods report several classes of metrics, as summarized in \autoref{tab:metric_families}.

Bit-recovery metrics, such as bit accuracy (BA), bit error rate (BER), and normalized correlation (NC), measure the similarity between the embedded payload and the payload recovered after transmission or distortion.
They characterize the reliability of message recovery at the bit level.
Payload-size metrics, such as the number of embedded bits, bits per pixel (BPP), and bits per second (BPS), quantify the nominal amount of information that a watermarking method can carry within an artifact or a unit of content.

Identity-attribution metrics are reported in some literature by computing attribution accuracy over a fixed registry containing $M$ candidate identities.
These metrics evaluate whether a recovered payload can be matched to the correct identity at a preselected operating point.
Finally, detection metrics, including detection accuracy, the true-positive and false-positive rates at a selected operating threshold (TPR/FPR), and the area under the receiver operating characteristic curve (AUC), are reported in some literature as \textit{zero-bit metrics} to evaluate whether a verifier can distinguish watermarked artifacts from unwatermarked ones.
Although multi-bit watermarks carry complex payloads, detection metrics are frequently reported to serve as measures of watermark presence.

\begin{table}[t]
\centering
\footnotesize
\setlength{\tabcolsep}{4pt}
\renewcommand{\arraystretch}{0.85}
\caption{Metric families commonly used in the evaluation of multi-bit watermarks.
}
\label{tab:metric_families}
\begin{tabular}{p{0.26\linewidth} p{0.32\linewidth} p{0.32\linewidth}}
\toprule
\textbf{Metric family} & \textbf{Example metrics} & \textbf{Representative works} \\
\midrule
Bit recovery & BA, BER, NC & \cite{kang2018dwt_dct_svd,natgunanathan2017patchwork,zhao2021fsvc,li2025voicemark}\\
Payload size & bits, BPP, BPS & \cite{zhu2018hidden,bui2025trustmark,natgunanathan2017patchwork}\\
Identity attribution & Acc. at fixed $M$ & \cite{sanroman2024audioseal,li2025voicemark}\\
Detection & Acc., TPR/FPR, AUC & \cite{sanroman2024audioseal}\\
\bottomrule
\end{tabular}
\end{table}

\subsection{Limitations of Existing Metrics}

While the aforementioned metrics describe useful properties of a watermarking system, none directly determines the maximum number of identities that can be reliably supported.

\mypara{Limitations}
For identity attribution, payload length provides only a nominal upper bound.
An $L$-bit payload exposes at most $2^L$ distinct bit strings, but the deployable identity scale can be much smaller once decoding errors and coding redundancy are considered.
Average bit-level metrics such as BA and BER are also incomplete summaries.
They aggregate over payload positions and trials, and therefore may hide non-uniform reliability across bit positions, correlations among bit errors, and other hidden properties of a particular mapping scheme.
These characteristics can materially change identity-decoding failures even when two channels have similar average BA.
Fixed-scale attribution tests evaluate only a preselected registry size $M$ and do not identify the largest reliable registry or the mapping scheme needed to attain it.
Finally, while detection metrics excel at confirming a watermark's presence, they are inadequate for evaluating identity attribution.
We empirically examine these limitations of traditional metrics in \autoref{sec:eval_initialization_as_ic_estimate} and \autoref{sec:eval_gap_analysis}.

\mypara{Overlooked Threats}
\label{sec:overlook_threats}
The limitations of existing metrics can lead to unsafe deployment configurations.
Consider a generative-AI platform that assigns a distinct watermark identity to each approved customer for content tracing.
Suppose the platform deploys a watermark with a 32-bit payload and high average bit accuracy (\eg, 98\%).
Because a 32-bit payload exposes a nominal space of up to $2^{32}$ identifiers, the platform may assume that the watermark can reliably support a large customer registry.

However, the reliably supportable identity scale can be substantially smaller than this nominal payload space.
A malicious entity can overwhelm the system's reliably supportable identity scale by registering a vast number of bot accounts.
When a generative AI platform overestimates its identity capacity based on existing metrics, identities may become indistinguishable, ultimately causing the customer registration system to collapse.
As a result, when a policy-violating artifact must be traced, the verifier may reject the artifact or, more seriously, attribute it to an unrelated customer.

Existing metrics provide no principled way to rule out such unsafe over-deployment.
Without an identity-capacity metric, the platform cannot determine before deployment whether its registry lies within the reliably supportable scale.
This motivates a deployment-oriented metric that directly quantifies the maximum number of identities that a multi-bit watermark can reliably support.

\section{Identity Capacity}
\label{sec:identity_capacity}

Existing bit-level metrics do not directly characterize the number of identities that a multi-bit watermarking method can reliably support.
This omission causes deployment problems mentioned in~\autoref{sec:overlook_threats}.
Building on the identity-attribution setting introduced in~\autoref{sec:bg_multibit}, we formalize the corresponding identity-level reliability objective.

\mypara{Identity Attribution Task}
Consider a watermarking method under evaluation with a maximum payload budget $L_{\mathrm{wm}}$.
For an active payload length $n \le L_{\mathrm{wm}}$ (as not all bits are always used for identity encoding), an identity encoder assigns each registered identity $i \in [M]$ to a distinct codeword $c_i \in \{0,1\}^{n}$, where $[M]=\{1,\ldots,M\}$.
These codewords form a registered codebook
\begin{equation}
    \mathcal{C}=\{c_1,\ldots,c_M\}.
    \label{eq:ic_codebook}
\end{equation}
After the embedded codeword passes through the watermarking pipeline and the transmission channel $\mathcal{T}$, an identity decoder
\begin{equation}
    g:\{0,1\}^{n}\rightarrow [M]\cup\{\bot\}
    \label{eq:identity_decoder}
\end{equation}
maps the recovered payload to either a registered identity or a rejection symbol $\bot$.

\mypara{Identity Failure}
For a ground-truth identity $i$ and an artifact $x$, the output of the complete identity-attribution pipeline is
\begin{equation}
    \hat{i}
    =
    g\!\left(
    \mathsf{Decode}
    \left(
    \mathcal{T}
    \left(
    \mathsf{Embed}(x,c_i)
    \right)
    \right)
    \right).
    \label{eq:identity_output}
\end{equation}
The probability of identity failure is defined as
\begin{equation}
    P_{\mathrm{fail}}(\mathcal{C},g,\mathcal{T})
    =
    \Pr[\hat{i}\ne i],
    \label{eq:identity_failure}
\end{equation}
where the ground-truth identity $i$ is sampled uniformly from $[M]$, and the probability is also taken over the artifact distribution and the randomness introduced by the watermarking pipeline and the transmission channel.
Both rejection and misattribution are counted as identity failures.

\mypara{Definition of Identity Capacity}
For the watermarking method under evaluation, a target transmission channel $\mathcal{T}$, a payload budget $L_{\mathrm{wm}}$, and a target failure budget $\alpha$, we define \emph{identity capacity} as the maximum number of registered identities that the method can reliably support:

\begin{equation} \label{eq:identity_capacity}
\begin{aligned}
    \mathsf{IC}(\alpha) &= \max_{1\le n\le L_{\mathrm{wm}},\,\mathcal{C},\,g} |\mathcal{C}| \\
    \text{s.t.} \quad & P_{\mathrm{fail}}(\mathcal{C},g,\mathcal{T}) \le \alpha, \quad \mathcal{C}\subseteq\{0,1\}^{n}.
\end{aligned}
\end{equation}

To facilitate comparisons across watermarking methods with different payload budgets, we additionally report \IC in bits:
\begin{equation}
    K_{\mathsf{IC}}(\alpha)
    =
    \log_2 \mathsf{IC}(\alpha).
    \label{eq:identity_capacity_bits}
\end{equation}

Our definition focuses on closed-set identity attribution, where the ground-truth identity belongs to a predefined registry and the artifact carries its assigned identity-bearing payload.
Within this setting, \IC is evaluated under a specified transmission condition, with the identity-to-payload mapping selected for that condition.
It therefore measures the maximum registry size that can be reliably supported under the specified condition, counting both rejection and misattribution as identity failures.
Consequently, different transmission conditions may yield different \IC values and selected mappings, and watermark-presence
detection and false acceptance involving unwatermarked or unregistered artifacts are out of the scope of this metric and require separate evaluation.
The main notation is summarized in~\autoref{tab:notation}.

\begin{table}[t]
\centering
\footnotesize
\setlength{\tabcolsep}{4pt}
\renewcommand{\arraystretch}{0.85}
\caption{Notation used for \IC definition and estimation.}
\label{tab:notation}
\begin{tabular}{@{}lp{0.72\columnwidth}@{}}
\toprule
\textbf{Symbol} & \textbf{Meaning} \\
\midrule
$\mathcal{T}$ & Target transmission condition \\
$\alpha$ & Target identity-failure budget \\
$L_{\mathrm{wm}}$ & Maximum watermark payload length \\
$n$ & Active payload length \\
$M$ & Number of registered identities \\
$\mathcal{C}$ & Identity codebook \\
$g$ & Identity decoder \\
$P_{\mathrm{fail}}$ & End-to-end identity-failure probability \\
$\mathsf{IC}$ & Identity capacity in number of identities \\
$K_{\mathsf{IC}}$ & Identity capacity in bits \\
$\mathcal{F}$ & Configured candidate mapping family \\
$a$ & Candidate mapping scheme \\
$\kappa_a$ & Identity bits supported by candidate $a$ \\
$\widehat P_{\mathrm{fail}}^{\mathrm{emp}}$ & Empirical end-to-end failure rate \\
$\widehat K_{\mathsf{IC}}^{\mathcal F}$ & Empirically validated achievable value within $\mathcal{F}$ \\
$K_{\mathsf{IC}}^{\mathrm{pred}}$ & Metric-informed rough estimate \\
\bottomrule
\end{tabular}
\end{table}

\subsection{Challenge of Exact Calculation}
\label{sec:ic_complexity}

Exactly calculating \ensuremath{\mathsf{IC}} requires jointly considering the active payload length, the identity-to-payload mapping, and the associated identity decoder.

For a fixed active payload length $n$, the \IC objective is closely related to the maximum-code-size problem studied in finite-blocklength channel coding~\cite{shannon1948mathematical,polyanskiy2010channel}.
Under idealized channel models, the largest message set supportable at blocklength $n$ and block error probability $\alpha$ can often be approximated as
\begin{equation}
    \log M^{*}(n,\alpha)
    =
    nC
    -
    \sqrt{nV}\,Q^{-1}(\alpha)
    +
    O(\log n),
    \label{eq:fbl_normal_approx}
\end{equation}
where $C$ is the channel capacity, $V$ is the channel dispersion, and $Q^{-1}$ is the inverse of the Gaussian tail function~\cite{polyanskiy2010channel}.

Directly applying such finite-blocklength approximations to multi-bit watermarking pipelines is generally not justified.
In standard discrete memoryless channel models, the block length $n$ represents repeated uses of a channel whose conditional distribution factorizes across channel uses.
In contrast, the $n$ recovered bits of a watermark payload need not correspond to independent uses of a fixed single-bit channel.
Their errors may be correlated, may vary across bit positions, and may depend on the embedded payload, the artifact, and the applied transformation.
Moreover, changing the active payload length may alter the watermark channel itself.

Consequently, commonly reported bit-level metrics, such as bit accuracy or bit error rate, are insufficient to determine the capacity and dispersion parameters required by standard finite-blocklength approximations.
Without idealized assumptions about the actual watermarking process, these basic metrics alone are insufficient to directly derive identity-level reliability through mathematical formulas.

\IC must therefore be assessed directly at the identity level by evaluating candidate identity-to-payload mappings and their associated decoders through the end-to-end watermarking pipeline.
However, even for a fixed payload length $n$ and a fixed registry size $M$, the number of possible codebooks is
\begin{equation}
    \binom{2^n}{M}.
    \label{eq:codebook_space}
\end{equation}
This count grows rapidly with the active payload length.

Evaluating a single candidate codebook is also costly.
Its identity failure probability must be measured across identities, artifacts, and channel realizations.
Each evaluation requires repeatedly executing the complete pipeline, including watermark embedding, transmission or distortion, watermark decoding, and identity decoding.

Consequently, exact optimization over all identity-to-payload mappings is computationally prohibitive, particularly for watermarking methods with long payloads.
For these reasons, in the remainder of this paper, we estimate \IC by searching over feasible families of deployable mapping schemes and validating them through the end-to-end watermarking pipeline.
The next section introduces an estimation framework that uses existing bit-level metrics to identify a promising search starting point and localized identity-level evaluation to determine the largest validated identity scale satisfying the target failure budget.

\section{Estimation of Identity Capacity}
\label{sec:ic_estimation}

\subsection{Intuition}
\label{sec:ic_estimation_intuition}

As discussed in \autoref{sec:ic_complexity}, exactly calculating \ensuremath{\mathsf{IC}} is computationally infeasible.
To make estimation tractable, we restrict the search to a finite family $\mathcal{F}$ of deployable mapping schemes and obtain an empirically validated achievable value $\widehat{\mathsf{IC}}^{\mathcal{F}}$ within this family.
A straightforward approach is to validate every candidate scheme and select the largest identity scale that satisfies the target failure budget.
However, this approach remains costly as the number of feasible candidates grows.

To reduce this cost, we leverage existing bit-level metrics as auxiliary information.
Using the average BER metric, we construct an \iid binary symmetric channel (BSC) as a lightweight reference for evaluating watermark errors.
While the BSC model ignores higher-order error structures, such as correlated errors, the BER still captures the first-order error probability, making it a reasonable reference for initialization.
We evaluate the candidate mapping schemes under this channel and select the largest candidate that satisfies the target failure budget as the initial search point.
As a simplified version of the full end-to-end evaluation, this procedure provides useful initial information at low computational cost.
Starting from this point, the search can focus on evaluating nearby candidate schemes through the complete watermarking pipeline, substantially reducing the number of candidates that require end-to-end validation.

\subsection{Overview}
\label{sec:ic_estimation_overview}

We estimate \ensuremath{\mathsf{IC}} over a finite family of deployable identity mapping schemes.
Let
\begin{equation}
    \mathcal{F}
    =
    \left\{
    \left(
    \mathcal{C}_a,
    g_a,
    n_a,
    \kappa_a
    \right)
    \right\}_{a\in A}
    \label{eq:candidate_family}
\end{equation}
denote the candidate family, where $\mathcal{C}_a\subseteq\{0,1\}^{n_a}$ is the codebook of candidate $a$, $g_a$ is its associated identity decoder, $n_a$ is its active payload length, and
\begin{equation}
    \kappa_a
    =
    \log_2
    \left|
    \mathcal{C}_a
    \right|
    \label{eq:candidate_identity_bits}
\end{equation}
is the number of identity bits supported by the candidate.
For a watermarking method with payload budget $L_{\mathrm{wm}}$, a candidate is feasible only if $n_a\le L_{\mathrm{wm}}$.

Our estimation consists of two components.

\mypara{Metric-Informed Initialization}
The first component uses existing bit-level metrics to identify a promising starting point for empirical search.
Specifically, we use the average BER measured for the watermarking method under the corresponding channel to construct an \iid BSC reference channel.
For each candidate mapping scheme, we estimate its identity failure probability analytically or through a lightweight simulation.
We select the largest candidate that satisfies the target failure budget as the initial candidate $a_{\mathrm{init}}$.
Its supported identity-bit length $k_{\mathrm{init}}$ determines the starting group for empirical search.
The initial candidate can also be interpreted as a rough estimate of \IC.
The detailed initialization process is described in \autoref{sec:metric_informed_initialization}.

\mypara{Localized End-to-End Search}
The second component refines the initial estimate through the complete watermarking pipeline.
We group feasible candidates according to the number of supported identity bits and start from the group associated with $k_{\mathrm{init}}$.
For each visited group, we evaluate whether at least one candidate satisfies the target empirical identity-failure budget.
The search moves toward larger identity-bit lengths when the current group is feasible and toward smaller lengths otherwise.
By evaluating nearby groups, the search corrects the initial estimate and obtains the final empirical estimate of \IC.
The complete procedure is described in \autoref{sec:localized_end_to_end_search}.

Together, these two components form an efficient estimation pipeline.
Metric-informed initialization provides a low-cost starting point, while localized end-to-end search obtains the final estimate through empirical validation.
Beyond these two core components, we also explore the use of initialization as a standalone rough estimator to evaluate how well existing bit-level metrics translate into \IC, and provide an open-source toolkit to facilitate \IC evaluation.

\mypara{Initialization as a Rough \IC Estimate}
Beyond serving as a search starting point, metric-informed initialization can also provide a standalone rough estimate of \IC without end-to-end candidate evaluation.
Specifically, the largest candidate that satisfies the target failure budget under the ideal channel determines this rough estimate.
This lightweight estimate enables rapid preliminary comparison across watermarking methods, channel conditions, and mapping families.
\autoref{sec:initialization_as_ic_estimate} further formalizes this rough estimate and analyzes the difference between it and the end-to-end estimate.

\mypara{Toolkit}
We provide a demonstration webpage~\cite{icestimate} for rapid rough estimation of \IC and a toolkit for complete \IC estimation~\cite{ictoolkit}.
The webpage estimates \IC from bit-level metrics using an idealized \iid transmission channel, while the toolkit enables practical end-to-end testing with any watermark that has been adapted to the encoding/decoding interface.
We refer the readers to \appref{app:toolkit} for the implementation details.

\subsection{Metric-Informed Initialization}
\label{sec:metric_informed_initialization}

The first component uses existing bit-level metrics to identify a promising initial candidate for empirical search.
Let $p=1-\mathrm{BA}$ denote the average BER measured for the watermarking method under the target transmission channel.
We construct an idealized binary symmetric channel with crossover probability $p$, following the classical abstraction of a memoryless bit-flip channel~\cite{shannon1948mathematical,polyanskiy2010channel}:
\begin{equation}
    \widetilde{m}
    =
    c_{a,i} \oplus e,
    \qquad
    e_j
    \overset{\mathrm{i.i.d.}}{\sim}
    \mathrm{Bernoulli}(p).
    \label{eq:bsc_model}
\end{equation}
This model replaces the complete, computationally expensive watermarking pipeline with an idealized bit channel whose error-vector distribution has maximum entropy subject to the observed average BER.

For each candidate scheme $a\in A$, we estimate its identity failure probability under this idealized channel. 
Assuming uniform sampling of identities, the exact identity failure probability is given by
\begin{equation}
    P_{\mathrm{fail}}^{\mathrm{BSC}}(a;p)
    =
    \frac{1}{|\mathcal{C}_a|}
    \sum_{i=1}^{|\mathcal{C}_a|}
    \sum_{\substack{e\in\{0,1\}^{n_a} \\ g_a(c_{a,i}\oplus e)\neq i}}
    p^{|e|} (1-p)^{n_a-|e|}.
    \label{eq:exact_bsc_failure}
\end{equation}
However, directly evaluating \autoref{eq:exact_bsc_failure} is intractable. 
An error vector of length $n_a$ possesses $2^{n_a}$ possible configurations, meaning the exact evaluation requires $O(|\mathcal{C}_a| 2^{n_a})$ decoder operations. 
Since no single algebraic simplification applies to general code--decoder pairs, we rely on two scalable estimation strategies depending on the structure exposed by the candidate decoder.

\mypara{Radius-Based Initialization}
For standard coding schemes (\eg, bounded-distance decoding of BCH codes), the identity decoder provides a guaranteed correction radius $\tau_a$ such that
\begin{equation}
    |e|\le \tau_a
    \quad\Longrightarrow\quad
    g_a(c_{a,i}\oplus e)=i.
    \label{eq:correction_radius}
\end{equation}
The correction radius specifies the number of payload errors that the mapping scheme is guaranteed to tolerate.
Under the idealized BSC channel, the total number of bit errors
$W = \sum_{j=1}^{n_a} e_j$
follows the binomial distribution $\mathrm{Binomial}(n_a,p)$.
We use the probability of exceeding this guaranteed correction radius as a computationally efficient upper bound on the identity failure probability:
\begin{align}
    P_{\mathrm{fail}}^{\mathrm{pred}}(a;p)
    &=
    \Pr[W>\tau_a]
    \notag\\
    &=
    1-
    \sum_{\ell=0}^{\tau_a}
    \binom{n_a}{\ell}
    p^\ell
    (1-p)^{n_a-\ell}.
    \label{eq:radius_based_prediction}
\end{align}
This calculation avoids the enumeration of individual error vectors.
Because errors beyond $\tau_a$ may still be decoded correctly, $P_{\mathrm{fail}}^{\mathrm{pred}}(a;p)$ is a conservative upper bound rather than the exact decoder-level failure probability.
Uncoded identity bits form the special case where $\tau_a=0$.

\mypara{Monte Carlo BSC Initialization}
Some candidate schemes provide a specific identity decoder but lack a rigid correction radius that fully summarizes their decoding behavior (e.g., soft-decision decoders or neural network-based mappers). 
For such candidates, we estimate the identity failure probability by directly simulating the identity decoder under the idealized BSC.

For the $\rho$-th simulation trial, we uniformly sample an identity $i_\rho \in [|\mathcal{C}_a|]$ and an error vector whose entries satisfy $E_{\rho,j} \overset{\mathrm{i.i.d.}}{\sim} \mathrm{Bernoulli}(p)$, and then apply the candidate decoder:
\begin{equation}
    \widetilde{i}_\rho
    =
    g_a
    \left(
    c_{a,i_\rho}\oplus E_\rho
    \right).
    \label{eq:bsc_decode}
\end{equation}
After $R_{\mathrm{BSC}}$ independent, lightweight channel simulation trials, the failure probability is estimated as
\begin{equation}
    P_{\mathrm{fail}}^{\mathrm{pred}}(a;p)
    =
    \frac{1}{R_{\mathrm{BSC}}}
    \sum_{\rho=1}^{R_{\mathrm{BSC}}}
    \mathbb{1}
    [
    \widetilde{i}_\rho\ne i_\rho
    ].
    \label{eq:mc_bsc_prediction}
\end{equation}

\mypara{Selecting the Initial Candidate}
For a target failure budget $\alpha$, the metric-informed approximation is
\begin{equation}
    K_{\mathsf{IC}}^{\mathrm{pred}}(\alpha)
    =
    \max_{a\in A}
    \left\{
    \kappa_a:
    n_a\le L_{\mathrm{wm}},
    \;
    P_{\mathrm{fail}}^{\mathrm{pred}}(a;p)\le\alpha
    \right\}.
    \label{eq:predicted_identity_capacity_bits}
\end{equation}

We select the largest candidate predicted to satisfy the reliability requirement:
\begin{equation}
    a_{\mathrm{init}}
    \in
    \operatorname*{arg\,max}_{a\in A}
    \left\{
    \kappa_a:
    n_a\le L_{\mathrm{wm}},
    \;
    P_{\mathrm{fail}}^{\mathrm{pred}}(a;p)\le\alpha
    \right\}.
    \label{eq:initial_candidate}
\end{equation}
If multiple candidates support the same number of identity bits, we prioritize the one with the lower predicted failure probability. 

The selected candidate provides the starting point for the end-to-end search.
It represents the largest identity scale supported under the lightweight reference channel.
The subsequent localized search refines this estimate through the complete watermarking pipeline.

\subsection{Localized End-to-End Search}
\label{sec:localized_end_to_end_search}

The second component refines the initial estimate through the complete end-to-end watermarking pipeline.
This evaluation accounts for the difference between the BSC reference channel and the actual watermarking pipeline.

For a candidate scheme $a$, the $\rho$-th end-to-end evaluation trial samples an artifact $x^{(\rho)}$ and a registered identity $i^{(\rho)}$. The system executes the full protocol to compute:
\begin{equation}
    \hat{i}_a^{(\rho)}
    =
    g_a
    \left(
    \mathsf{Decode}
    \left(
    \mathcal{T}
    \left(
    \mathsf{Embed}
    \left(
    x^{(\rho)},
    c_{a,i^{(\rho)}}
    \right)
    \right)
    \right)
    \right).
    \label{eq:empirical_identity_output}
\end{equation}
After $R_{\mathrm{emp}}$ independent end-to-end trials, the empirical identity failure probability is estimated as
\begin{equation}
    \widehat{P}_{\mathrm{fail}}^{\mathrm{emp}}(a)
    =
    \frac{1}{R_{\mathrm{emp}}}
    \sum_{\rho=1}^{R_{\mathrm{emp}}}
    \mathbb{1}
    \left[
    \hat{i}_a^{(\rho)}
    \ne
    i^{(\rho)}
    \right].
    \label{eq:empirical_failure_estimator}
\end{equation}
Both rejection
$\left(
\hat{i}_a^{(\rho)}=\bot
\right)$
and misattribution are counted as identity failures.

\mypara{Localized Directional Search}
To avoid an exhaustive empirical evaluation of every feasible candidate in $\mathcal{F}$, we initialize the search at $a_{\mathrm{init}}$ (derived from \autoref{eq:initial_candidate}) and perform a localized directional search.

For the candidate mappings, candidates supporting the same number of identity bits are grouped together.
The search starts from the group containing $a_{\mathrm{init}}$, whose identity-bit length is $k_{\mathrm{init}} = \kappa_{a_{\mathrm{init}}}$.
For each visited group, candidates are evaluated end-to-end until either one candidate satisfies the empirical failure budget or all candidates in the group have been evaluated.
If the current group contains a feasible candidate, the search proceeds toward the next larger identity-bit length.
Otherwise, it moves toward the next smaller group.
The visited groups refine the initial estimate and determine the final empirical estimate of achievable \IC.

For a configured candidate family $\mathcal{F}$, we denote the resulting empirical estimate of achievable \IC in bits as $\widehat{K}_{\mathsf{IC}}^{\mathcal{F}}(\alpha)$, and the corresponding estimated number of identities is
\begin{equation}
    \widehat{\mathsf{IC}}^{\mathcal{F}}(\alpha)
    =
    2^{
    \widehat{K}_{\mathsf{IC}}^{\mathcal{F}}(\alpha)
    }.
    \label{eq:empirical_identity_capacity}
\end{equation}

Localized directional search provides an efficiency-oriented estimate over the configured candidate family.
The complete algorithm is given in~\appref{app:localized_search}, and the exhaustive-enumeration cross-checks are described in~\appref{app:cross-check}.

\subsection{Initialization as a Rough \IC Estimate}
\label{sec:initialization_as_ic_estimate}

Metric-informed initialization selects the largest candidate that satisfies the target failure budget under the BSC reference channel.
In addition to providing the starting point for localized end-to-end search, its supported identity-bit length can be used as a standalone rough estimate of \IC.
This lightweight estimate enables rapid preliminary assessment without executing the complete watermarking pipeline.

For a watermarking method, transmission condition, and mapping family $\mathcal{F}$, let $K_{\mathsf{IC}}^{\mathrm{pred}}$ denote the largest identity-bit length judged feasible by metric-informed initialization, and let $\widehat{K}_{\mathsf{IC}}^{\mathcal F}$ denote the achievable value measured through localized end-to-end validation.
We define the signed capacity-level gap as $\Delta K_{\mathsf{IC}}=K_{\mathsf{IC}}^{\mathrm{pred}}-\widehat{K}_{\mathsf{IC}}^{\mathcal F}$, where a positive value indicates an optimistic rough estimate and a negative value indicates a conservative one.

To analyze the source of this gap at the candidate level, consider a mapping scheme $a=(\mathcal{C}_a,g_a)$ and let $p=1-\mathrm{BA}$ denote the payload-wide average BER measured from the watermarking pipeline.
We compare three failure probabilities:
\begin{itemize}[leftmargin=*, itemsep=0.5\baselineskip]
\item $P_{\mathrm{fail}}^{\mathrm{emp}}(a)$, measured through the complete watermarking pipeline;
\item $P_{\mathrm{fail}}^{\mathrm{BSC}}(a;p)$, obtained by applying the same identity decoder under the BSC reference channel with average BER $p$;
\item $P_{\mathrm{fail}}^{\mathrm{pred}}(a;p)$, obtained from the bit-level metric estimator used for initialization.
\end{itemize}
The signed candidate-level difference decomposes as
\begin{align}
& P_{\mathrm{fail}}^{\mathrm{emp}}(a) - P_{\mathrm{fail}}^{\mathrm{pred}}(a;p)
\notag \\
&\quad =
\underbrace{
P_{\mathrm{fail}}^{\mathrm{emp}}(a) - P_{\mathrm{fail}}^{\mathrm{BSC}}(a;p)
}_{\Delta_{\mathrm{wm}}(a)}
+
\underbrace{
P_{\mathrm{fail}}^{\mathrm{BSC}}(a;p) - P_{\mathrm{fail}}^{\mathrm{pred}}(a;p)
}_{\Delta_{\mathrm{pred}}(a)}.
\label{eq:gap_decomposition}
\end{align}
Here, $\Delta_{\mathrm{wm}}$ measures the difference introduced by replacing the actual watermarking pipeline with the BSC reference channel, while $\Delta_{\mathrm{pred}}$ measures the approximation introduced by the lightweight estimator used during initialization.
\autoref{sec:eval_initialization_as_ic_estimate} evaluates the accuracy of the rough estimate, and \autoref{sec:eval_gap_analysis} analyzes the two gap terms.

\begin{table}[!t]
\centering
\footnotesize
\setlength{\tabcolsep}{7pt}
\renewcommand{\arraystretch}{0.85}
\caption{
Summary of representative multi-bit watermarking methods considered in the \IC evaluation. 
The first four methods are traditional signal-processing-based data watermarking approaches, while the last four are learning-based neural watermarking methods.
\textbf{Payload} denotes the evaluated watermark payload length supported by the corresponding model checkpoint or implementation.
\textbf{Metrics} lists the evaluation metrics reported in the original papers.
}
\label{tab:method_survey}
\begin{tabular}{cccc}
\toprule
\textbf{Method} & \textbf{Modality} & \textbf{Payload} & \textbf{Metrics} \\
\midrule
\Patchwork~\cite{natgunanathan2017patchwork} & Audio & 40 bits & BER, BPS \\
\FSVC~\cite{zhao2021fsvc} & Audio & 40 bits & BER, BPS \\
\DwtDct~\cite{kang2018dwt_dct_svd} & Image & 64 bits & BER, NC \\
\SVDChang~\cite{chang2005svd} & Image & 64 bits & BER, NC \\
\midrule
\AudioSeal~\cite{sanroman2024audioseal} & Audio & 16 bits & FAR, AUC, Attr. Acc. \\
\VoiceMark~\cite{li2025voicemark} & Audio & 16 bits & BA, FAR \\
\HiDDeN~\cite{zhu2018hidden} & Image & 30 bits & BA, BPP \\
\TrustMark~\cite{bui2025trustmark} & Image & 100 bits & BA \\
\bottomrule
\end{tabular}
\end{table}

\section{Evaluation}
\label{sec:evaluation}

\subsection{Research Questions}
\label{sec:eval_research_questions}

We organize the evaluation around the following research questions.

\mypara{RQ1}
How many identities can representative multi-bit watermarking methods reliably support under different mapping schemes and transmission channel conditions?

\mypara{RQ2}
How much does metric-informed initialization reduce the cost of end-to-end \IC estimation?

\mypara{RQ3}
What governs the gap between bit-level performance and identity capacity?

\begin{table*}[t]
\centering
\footnotesize
\setlength{\tabcolsep}{10pt}
\renewcommand{\arraystretch}{0.85}
\caption{Empirical estimates of achievable \IC across different watermark settings and coding families.
Localized-search results are additionally cross-checked against full-pool enumeration over 36 representative settings in~\appref{app:cross-check}.
$\dagger$ marks boundaries with Wilson 95\% confidence interval upper bounds $>5\%$; full intervals and discussion are in~\appref{app:uncertainty}.}
\label{tab:capacity_results_l3}
\begin{tabular}{lcrrrrrrl}
\toprule
\textbf{Method} & \textbf{\makecell{\textbf{Transmission}\\\textbf{Channel}}} & \textbf{Payload} & \textbf{BA (\%)} & \textbf{$\widehat K_{\mathsf{IC}}^{\mathrm{No\text{-}ECC}}$} & \textbf{$\widehat K_{\mathsf{IC}}^{\mathrm{BCH}}$} & \textbf{$\widehat K_{\mathsf{IC}}^{\mathrm{RM}}$} & \textbf{Best} & \textbf{Selected Code} \\
\midrule
\AudioSeal & Clean & 16 & 100.00 & 16 & 11 & 11 & 16 & No-ECC \\
\VoiceMark & Clean & 16 & 99.85 & 16 & 11 & 11 & 16 & No-ECC \\
\Patchwork & Clean & 40 & 100.00 & 40 & 34 & 33 & 40 & No-ECC \\
\FSVC & Clean & 40 & 100.00 & 40 & 34 & 33 & 40 & No-ECC \\
\DwtDct & Clean & 64 & 99.73 & 64 & 57 & 57 & 64 & No-ECC \\
\SVDChang & Clean & 64 & 98.71 & \cifrag{3} & \cifrag{39} & \cifrag{35} & \cifrag{39} & BCH \\
\HiDDeN & Clean & 30 & 99.97 & 30 & 25 & 24 & 30 & No-ECC \\
\TrustMark & Clean & 100 & 99.95 & \cifrag{100} & 93 & 92 & \cifrag{100} & No-ECC \\
\midrule
\AudioSeal & Gaussian & 16 & 99.63 & \cifrag{15} & 11 & 11 & \cifrag{15} & No-ECC \\
\VoiceMark & Gaussian & 16 & 84.49 & 0 & 2 & 1 & 2 & BCH \\
\Patchwork & Gaussian & 40 & 94.31 & \cifrag{17} & \cifrag{17} & \cifrag{16} & \cifrag{17} & No-ECC, BCH \\
\FSVC & Gaussian & 40 & 83.39 & 0 & 1 & 1 & 1 & BCH, RM \\
\DwtDct & Gaussian & 64 & 99.55 & \cifrag{33} & \cifrag{57} & \cifrag{57} & \cifrag{57} & BCH, RM \\
\SVDChang & Gaussian & 64 & 91.05 & 0 & \cifrag{9} & 7 & \cifrag{9} & BCH \\
\HiDDeN & Gaussian & 30 & 73.54 & 0 & 1 & 0 & 1 & BCH \\
\TrustMark & Gaussian & 100 & 99.89 & \cifrag{57} & 93 & 92 & 93 & BCH \\
\bottomrule
\end{tabular}
\end{table*}

\subsection{Experimental Setup}
\label{sec:eval_settings}

\mypara{Watermarking Methods}
To evaluate \IC across heterogeneous watermarking designs, we consider 8 multi-bit watermarking methods covering both image and audio modalities.
The selected methods span traditional signal-processing approaches and learning-based neural systems, with evaluated payload lengths ranging from 16 to 100 bits.
Their originally reported metrics are summarized in~\autoref{tab:method_survey}, with additional implementation details provided in~\appref{app:setup_methods}.

\mypara{Datasets and Transmission Channel Conditions}
We use validation images from the COCO dataset and speech clips from the VCTK dataset for image and audio watermarking~\cite{lin2014coco, veaux2019vctk}.
Each method is evaluated under both a clean transmission channel and a Gaussian-noise transmission channel.
The clean channel measures watermark recovery behavior, while Gaussian noise provides a controlled distortion condition for comparison.
We additionally evaluated 4 structured transmission channels beyond the clean and Gaussian-noise channels, including JPEG and MP3 compression, image resizing, and audio resampling, with results reported in~\appref{app:structured_channels}.
The dataset sampling procedure and distortion parameters are specified in~\appref{app:setup_datasets_channels}.

\mypara{Candidate Mapping Schemes}
We evaluate No-ECC mappings, shortened BCH codes, and shortened Reed--Muller codes in our experiments.
These families represent different trade-offs between identity payload and error-correction redundancy in identity-mapping choices.
Their construction and parameterization are described in~\appref{app:setup_mapping_schemes}.

\mypara{Evaluation Protocol}
Unless otherwise specified, we use an identity-failure budget of $\alpha=5\%$.
For each candidate mapping, we estimate the empirical identity-failure probability over $R_{\mathrm{emp}}=1000$ end-to-end trials, counting both rejection and misattribution as failures.
We report the largest evaluated identity scale whose empirical failure rate does not exceed $\alpha$.
We additionally mark boundaries with Wilson 95\% confidence interval upper bounds above 5\% in~\autoref{tab:capacity_results_l3}, with full intervals and discussion reported in~\appref{app:uncertainty}.

\subsection{Practical Identity Capacity of Watermarks}

To answer RQ1, we measure achievable \IC under No-ECC, shortened BCH, and shortened RM mappings. \autoref{tab:capacity_results_l3} reports the resulting identity-bit estimates and best configuration under the prescribed failure budget.

\mypara{Achievable \IC can be substantially lower than the nominal payload length}
The results show that payload length provides only an upper bound on the achievable identity scale.
Under the clean channel, seven of eight methods use their full payloads, while \SVDChang supports only 39 of 64 identity bits.
Under Gaussian noise, \SVDChang and \FSVC drop to 9/64 and 1/40 identity bits, respectively, showing that an $L$-bit payload need not support $2^L$ reliable identities.

\mypara{Neither payload length nor average BA alone characterizes \IC}
Cross-method comparisons further show that bit-level metrics cannot reliably rank watermarking methods by achievable identity scale.
Under Gaussian noise, 16-bit \AudioSeal supports 15 identity bits, whereas 40-bit \FSVC supports only 1. 
For \TrustMark, a 0.06\% BA decrease reduces capacity from 100 to 93 bits, corresponding to a $128\times$ reduction in reliably distinguishable identities.
Thus, similar bit-level performance can correspond to substantially different achievable capacities.

\begin{DIFnomarkup}
\begin{table*}[t]
\centering
\setlength{\tabcolsep}{8pt}
\renewcommand{\arraystretch}{0.85}
\caption{
Candidate-search cost of metric-informed initialization.
\emph{Pool} denotes the number of feasible candidate schemes.
\emph{Visited} denotes the number of candidates traversed by localized end-to-end search.
\emph{Frac.} is calculated as $\textit{Visited}/\textit{Pool}$.
}
\label{tab:search_efficiency}
\begin{tabular}{@{}lcrrrrrrrrr@{}}
\toprule
\multirow{2}{*}{\textbf{Method}} & \multirow{2}{*}{\makecell{\textbf{Transmission}\\\textbf{Channel}}} & \multicolumn{3}{c}{\textbf{No-ECC}} & \multicolumn{3}{c}{\textbf{BCH}} & \multicolumn{3}{c}{\textbf{RM}} \\
\cmidrule(lr){3-5} \cmidrule(lr){6-8} \cmidrule(lr){9-11}
& & \textbf{Pool} & \textbf{Visited} & \textbf{Frac.} & \textbf{Pool} & \textbf{Visited} & \textbf{Frac.} & \textbf{Pool} & \textbf{Visited} & \textbf{Frac.} \\
\midrule
\AudioSeal & Clean    & 16  & 1  & 6.25\%  & 97   & 2   & 2.06\%  & 473   & 5    & 1.06\% \\
\VoiceMark & Clean    & 16  & 1  & 6.25\%  & 97   & 2   & 2.06\%  & 473   & 5    & 1.06\% \\
\Patchwork & Clean    & 40  & 1  & 2.50\%  & 564  & 1   & 0.18\%  & 3705  & 3    & 0.08\% \\
\FSVC      & Clean    & 40  & 1  & 2.50\%  & 564  & 1   & 0.18\%  & 3705  & 3    & 0.08\% \\
\DwtDct    & Clean    & 64  & 47 & 73.44\% & 1388 & 2   & 0.14\%  & 10329 & 3    & 0.03\% \\
\SVDChang  & Clean    & 64  & 2  & 3.12\%  & 1388 & 129 & 9.29\%  & 10329 & 576  & 5.58\% \\
\HiDDeN    & Clean    & 30  & 1  & 3.33\%  & 344  & 1   & 0.29\%  & 2033  & 4    & 0.20\% \\
\TrustMark & Clean    & 100 & 1  & 1.00\%  & 2805 & 1   & 0.04\%  & 22435 & 2    & 0.01\% \\
\midrule
\AudioSeal & Gaussian & 16  & 4  & 25.00\% & 97   & 2   & 2.06\%  & 473   & 5    & 1.06\% \\
\VoiceMark & Gaussian & 16  & 1  & 6.25\%  & 97   & 45  & 46.39\% & 473   & 205  & 43.34\% \\
\Patchwork & Gaussian & 40  & 18 & 45.00\% & 564  & 98  & 17.38\% & 3705  & 1093 & 29.50\% \\
\FSVC      & Gaussian & 40  & 1  & 2.50\%  & 564  & 81  & 14.36\% & 3705  & 733  & 19.78\% \\
\DwtDct    & Gaussian & 64  & 24 & 37.50\% & 1388 & 2   & 0.14\%  & 10329 & 3    & 0.03\% \\
\SVDChang  & Gaussian & 64  & 1  & 1.56\%  & 1388 & 372 & 26.80\% & 10329 & 1146 & 11.09\% \\
\HiDDeN    & Gaussian & 30  & 1  & 3.33\%  & 344  & 62  & 18.02\% & 2033  & 290  & 14.26\% \\
\TrustMark & Gaussian & 100 & 14 & 14.00\% & 2805 & 1   & 0.04\%  & 22435 & 2    & 0.01\% \\
\midrule
\multicolumn{2}{l}{\textbf{All settings}} & \textbf{740} & \textbf{119} & \textbf{16.08\%} & \textbf{14494} & \textbf{802} & \textbf{5.53\%} & \textbf{106964} & \textbf{4078} & \textbf{3.81\%} \\
\bottomrule
\end{tabular}
\end{table*}
\end{DIFnomarkup}

\mypara{The appropriate mapping scheme depends on transmission channel conditions}
The results show that identity-to-payload mapping is an important deployment configuration.
For highly reliable channels, coding redundancy may reduce the identity scale by consuming payload bits otherwise available for identity information.
In seven of eight clean settings, the best-performing configuration is No-ECC.
Under Gaussian noise, however, error-correcting codes become beneficial in six of eight settings.
This dependence persists under the structured conditions.
For example, \TrustMark supports $K=100$ with No-ECC after resizing, but only $K=86$ with BCH under JPEG compression.

\mypara{Code-family selection can significantly affect achievable capacity}
Different coding families can yield different identity scales even when applied to the same watermark channel.
Within the evaluated candidate pool, shortened BCH codes consistently match or outperform shortened RM codes.
For \SVDChang under the clean channel, BCH supports 39 identity bits, whereas RM supports 35 bits.
This 4-bit difference corresponds to a $16\times$ difference in reliably supported identities.
Together, these results show that achievable \IC can vary substantially across transmission conditions and depends jointly on the watermarking pipeline, target transmission condition, and mapping scheme.

\begin{rqanswerbox}
\textbf{Answer to RQ1.}
The achievable \IC varies substantially across watermarking methods and transmission channel conditions, often falling far below the nominal scale implied by their full payload lengths.
Payload length and average BA alone are insufficient to determine the practical identity scale.
Therefore, to obtain an achievable \IC that depends jointly on the pipeline, channel, and mapping scheme, we need end-to-end evaluation of candidate mapping schemes.
\end{rqanswerbox}

\subsection{Effectiveness of Metric-Informed Initialization}
\label{sec:eval_search_efficiency}

To answer RQ2, we compare localized search with exhaustive enumeration using the number of end-to-end candidate evaluations as the primary search cost. 
Wall-clock runtime and resource usage are reported in~\appref{app:computational_cost}.

\autoref{tab:search_efficiency} reports the candidate-search cost for No-ECC, BCH, and RM mapping schemes.
Across all evaluated settings and mapping families, exhaustive enumeration would require evaluating 122,198 candidate schemes.
With metric-informed initialization, localized search visits only 4,999 candidates, corresponding to 4.09\% of the complete search space.
Equivalently, the proposed strategy reduces the number of end-to-end candidate evaluations by $24.44\times$ overall.

\mypara{Metric-informed initialization consistently reduces search cost}
The efficiency improvement is observed across all three mapping families.
For No-ECC mappings, localized search visits 119 of 740 feasible candidates, corresponding to 16.08\% of exhaustive-search cost, or a $6.22\times$ reduction.
For BCH mappings, the strategy visits 802 of 14,494 candidates, corresponding to 5.53\% of the search space, or an $18.07\times$ reduction.
For RM mappings, localized search visits 4,078 of 106,964 candidates, corresponding to 3.81\% of the search space, or a $26.23\times$ reduction.

\begin{DIFnomarkup}
\begin{table*}[t]
\centering
\setlength{\tabcolsep}{6pt}
\renewcommand{\arraystretch}{0.85}
\caption{
Capacity-level comparison between metric-informed estimates and end-to-end measurements.
$K_{\mathsf{IC}}^{\mathrm{pred}}$ denotes the identity-bit estimate obtained from bit-level metrics and the idealized bit-channel model.
$\widehat K_{\mathsf{IC}}^{\mathcal F}$ denotes the achievable \IC measured through the complete watermarking pipeline.
For each procedure, \emph{Best} is the maximum value across No-ECC, BCH, and RM mappings.
The final column reports $\Delta K_{\mathsf{IC}} = K_{\mathsf{IC}}^{\mathrm{pred}}-\widehat K_{\mathsf{IC}}^{\mathcal F}$.
}
\label{tab:capacity_results_detailed}
\begin{tabular}{@{}lcrr|rrrr|rrrr|c@{}}
\toprule 
\multirow{2}{*}{\textbf{Method}} & 
\multirow{2}{*}{\textbf{\makecell{\textbf{Transmission}\\\textbf{Channel}}}} & 
\multirow{2}{*}{\textbf{Payload}} & 
\multirow{2}{*}{\textbf{BA (\%)}} &
\multicolumn{4}{c|}{$\boldsymbol{K_{\mathsf{IC}}^{\mathrm{pred}}}$} &
\multicolumn{4}{c|}{$\boldsymbol{\widehat K_{\mathsf{IC}}^{\mathcal F}}$} &
\multirow{2}{*}{\textbf{$\Delta K_{\mathsf{IC}}$}} \\
\cmidrule(lr){5-8}
\cmidrule(lr){9-12}
& & & & \textbf{No-ECC} & \textbf{BCH} & \textbf{RM} & \textbf{Best} & \textbf{No-ECC} & \textbf{BCH} & \textbf{RM} & \textbf{Best} & \\
\midrule
\AudioSeal & Clean & 16 & 100.00 & 16 & 11 & 11 & 16 & 16 & 11 & 11 & 16 & 0 \\
\VoiceMark & Clean & 16 & 99.85 & 16 & 11 & 11 & 16 & 16 & 11 & 11 & 16 & 0 \\
\Patchwork & Clean & 40 & 100.00 & 40 & 34 & 33 & 40 & 40 & 34 & 33 & 40 & 0 \\
\FSVC & Clean & 40 & 100.00 & 40 & 34 & 33 & 40 & 40 & 34 & 33 & 40 & 0 \\
\DwtDct & Clean & 64 & 99.73 & 18 & 57 & 57 & 57 & 64 & 57 & 57 & 64 & -7 \\
\SVDChang & Clean & 64 & 98.71 & 3 & 51 & 42 & 51 & 3 & 39 & 35 & 39 & 12 \\
\HiDDeN & Clean & 30 & 99.97 & 30 & 25 & 24 & 30 & 30 & 25 & 24 & 30 & 0 \\
\TrustMark & Clean & 100 & 99.95 & 100 & 93 & 92 & 100 & 100 & 93 & 92 & 100 & 0 \\
\midrule
\AudioSeal & Gaussian & 16 & 99.63 & 13 & 11 & 11 & 13 & 15 & 11 & 11 & 15 & -2 \\
\VoiceMark & Gaussian & 16 & 84.49 & 0 & 1 & 1 & 1 & 0 & 2 & 1 & 2 & -1 \\
\Patchwork & Gaussian & 40 & 94.31 & 0 & 13 & 9 & 13 & 17 & 17 & 16 & 17 & -4 \\
\FSVC & Gaussian & 40 & 83.39 & 0 & 1 & 2 & 2 & 0 & 1 & 1 & 1 & 1 \\
\DwtDct & Gaussian & 64 & 99.55 & 11 & 57 & 57 & 57 & 33 & 57 & 57 & 57 & 0 \\
\SVDChang & Gaussian & 64 & 91.05 & 0 & 18 & 9 & 18 & 0 & 9 & 7 & 9 & 9 \\
\HiDDeN & Gaussian & 30 & 73.54 & 0 & 1 & 1 & 1 & 0 & 1 & 0 & 1 & 0 \\
\TrustMark & Gaussian & 100 & 99.89 & 45 & 93 & 92 & 93 & 57 & 93 & 92 & 93 & 0 \\
\bottomrule
\end{tabular}
\end{table*}
\end{DIFnomarkup}

\mypara{Search efficiency depends on payload error distribution}
The number of visited candidates varies across watermark settings.
When the payload-error distribution is close to the \iid abstraction, initialization lies near the end-to-end feasibility boundary and localized search evaluates only a small neighborhood.
Larger deviations can place the initialization farther from the boundary and require broader traversal.
Nevertheless, the method evaluates only a fraction of the complete candidate pool, substantially reducing \IC estimation cost.

\mypara{Comparison with exhaustive enumeration}
Localized directional search does not guarantee global optimality over arbitrary mapping pools.
To examine whether it recovers the full-pool empirical boundary in the structured candidate spaces evaluated, we exhaustively enumerate No-ECC and BCH for all methods, and RM for \AudioSeal and \HiDDeN.
Across all 36 settings, localized search returns exactly the same point-estimate capacity boundary as full-pool enumeration.
Complete results are reported in~\appref{app:cross-check}.

\begin{rqanswerbox}
\textbf{Answer to RQ2.}
Metric-informed initialization substantially reduces the cost of end-to-end \IC estimation, decreasing candidate evaluations by $24.44\times$ overall and visiting only 4.09\% of the complete search space.
This efficiency gain is highly significant in practice.
It exceeds $100\times$ in 7 of the 16 evaluated settings and reaches up to $6335\times$ in the most favorable case.
The extent of this reduction depends largely on the payload-error distribution.
The closer the actual distribution aligns with the \iid abstraction used during initialization, the faster the localized search converges.
\end{rqanswerbox}

\subsection{Initialization as a Rough \IC Estimate}
\label{sec:eval_initialization_as_ic_estimate}

To answer the first part of RQ3, we evaluate whether metric-informed initialization provides an informative estimate of \IC.
As formalized in \autoref{sec:initialization_as_ic_estimate}, $K_{\mathsf{IC}}^{\mathrm{pred}}$ is the largest identity-bit length judged feasible by initialization, $\widehat{K}_{\mathsf{IC}}^{\mathcal F}$ is the achievable value measured through full estimation, and $\Delta K_{\mathsf{IC}}$ is their signed difference.

As shown in \autoref{tab:capacity_results_detailed}, the metric-informed estimate identifies the same best identity-bit length as the end-to-end measurement in 9 of the 16 evaluated settings.
This agreement is particularly common when the watermark channel is sufficiently reliable.
In such cases, both procedures either identify the full payload as feasible or select the same structured mapping scheme as the largest feasible candidate.

The remaining seven settings exhibit non-zero differences, and the discrepancies occur in both directions.
In three settings, the metric-informed estimate is optimistic.
The largest positive difference occurs for \SVDChang under the clean channel, where the metric-informed procedure estimates 51 identity bits, whereas the end-to-end pipeline supports only 39 bits.
The resulting 12-bit difference corresponds to a $2^{12}=4096\times$ overestimate in the number of supported identities.
In four settings, the metric-informed estimate is conservative.
For example, under the clean channel, \DwtDct is estimated to support 57 identity bits, whereas the end-to-end pipeline supports the full 64-bit payload.

These results show that the relationship between bit-level performance and \IC is not characterized by a fixed one-sided bias.
Metric-informed estimation provides an accurate initialization point in many settings, but it can also yield optimistic or conservative estimates depending on the watermarking pipeline and mapping scheme.

\begin{figure*}[t]
\centering
\includegraphics[width=1.0\linewidth]{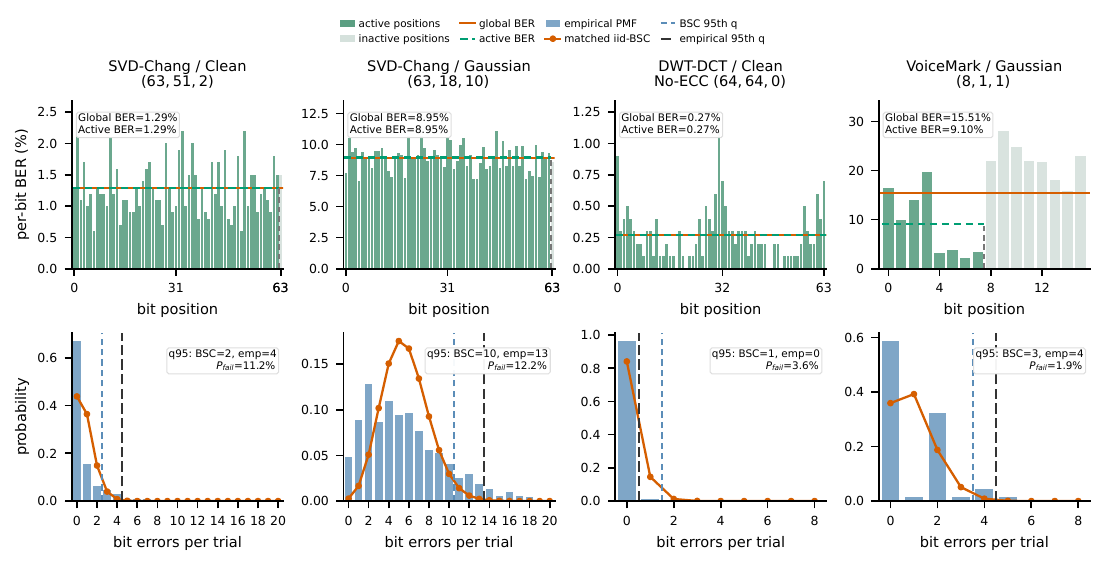}
\caption{
Representative examples of watermark-channel characterization gaps.
Top: per-position BER, together with the payload-wide BER and activated-position BER.
Bottom: empirical trial-level bit-error counts compared with a matched \iid BSC and binomial reference; vertical lines mark the 95th percentiles.
}
\label{fig:watermark_channel_characterization}
\end{figure*}

\subsection{Gap of Rough and End-to-End Estimates}
\label{sec:eval_gap_analysis}

The capacity-level comparison alone does not reveal the source of these differences.
As formalized in \autoref{sec:initialization_as_ic_estimate}, we decompose the candidate-level failure difference into the watermark-channel characterization gap $\Delta_{\mathrm{wm}}$ and the code-level approximation gap $\Delta_{\mathrm{pred}}$.

\mypara{Code-Level Approximation Gap}
We first examine the code-level approximation term $\Delta_{\mathrm{pred}}$.
For structured mapping schemes, metric-informed initialization uses a computationally inexpensive radius-based estimator.
Given a candidate code with guaranteed correction radius $t$, the estimator treats the event of observing more than $t$ bit errors as a decoding failure.
To determine whether this approximation meaningfully affects the resulting capacity estimate, we compare the radius-based estimator with a decoder-level BSC reference.
At the candidate level, the mean signed difference $P_{\mathrm{fail}}^{\mathrm{pred}}-P_{\mathrm{fail}}^{\mathrm{BSC}}$ is 0.0506 percentage points over the 32 selected BCH and RM candidates, with a mean absolute difference of 0.0674 percentage points.
The comparison protocol and capacity-level results are reported in~\appref{app:code_level_approximation_capacity}.
These results indicate
that the code-level surrogate is not the primary source of the observed discrepancies.
We therefore turn to the second component of the decomposition: the watermark-channel characterization gap, $\Delta_{\mathrm{wm}}$.

\mypara{Watermark-Channel Characterization Gap}
\autoref{fig:watermark_channel_characterization} illustrates why $\Delta_{\mathrm{wm}}$ can be non-zero in some situations.
The top row compares the payload-wide BER with the activated-position BER.
The bottom row compares the empirical distribution of the trial-level error count with the binomial distribution produced by an \iid BSC matched to the average bit-error probability of the candidate.

First, the activated positions may not have the same bit accuracy as the full payload.
A mapping scheme often uses only a subset of the available watermark positions, and these positions can be more or less reliable than the payload average.
The \VoiceMark Gaussian example illustrates this effect directly: the global BER is 15.51\%, whereas the activated positions used by the $(8,1,1)$ code have a BER of 9.10\%.
Thus, a BSC parameterized by the global BA represents a noisier channel than the real channel.
We use payload-wide BER by default because it is commonly available; richer candidate-specific statistics, such as activated-position BER, can refine initialization without changing the subsequent end-to-end search.

Second, even when the activated-position BER matches the global BER, the error-count distribution can still differ from the \iid BSC model.
The first three columns illustrate this case.
Let $W=\sum_{j=1}^{n_a}E_j$ denote the number of bit errors in one trial for a candidate with active payload length $n_a$.
Under an \iid BSC with crossover probability $p$, $W\sim\operatorname{Binomial}(n_a,p)$.
Real watermarking pipelines can violate both components of this assumption: BA can vary across positions, and bit errors can be correlated across positions.
These deviations alter the tail probability around the correction boundary of the decoder.

For \SVDChang, the empirical distribution has a heavier upper tail than the matched BSC.
Under the clean channel, the empirical 95th percentile is 4 errors, whereas the BSC 95th percentile is 2.
Under Gaussian noise, the empirical 95th percentile is 13 errors, whereas for the BSC it is 10.
These heavier tails place more trials beyond the correction radius, producing empirical identity-failure rates of 11.2\% and 12.2\%, higher than their matched \iid BSC predictions.

The opposite pattern also occurs.
For \DwtDct under the clean channel, the empirical errors are concentrated at zero, whereas the BSC 95th percentile is 1.
This pattern indicates that the real payload-error distribution is more concentrated at zero than the matched BSC.
Thus, deviations from the \iid BSC can either increase or decrease the real failure rate, depending on how non-uniform bit reliabilities and cross-bit dependencies jointly reshape the error distribution.

\begin{rqanswerbox}
\textbf{Answer to RQ3.}
Average BA serves as an informative search signal for locating the relevant candidate region, particularly when the watermark channel approximates an \iid model.
However, it does not provide a definitive capacity guarantee.
The translation from bit-level performance to \IC is governed by the payload positions a mapping scheme activates and the distribution of bit errors.
Because average metrics cannot fully capture these complex error dynamics, the \IC estimation must always be validated through the full pipeline.
\end{rqanswerbox}

\section{Takeaways \& Discussions}
\label{sec:discussion}

\mypara{Identity capacity should be reported for identity-bearing watermarks}
When a multi-bit watermark is used for identity attribution, payload length and average bit-level metrics are insufficient for deployment planning.
Payload length provides only a nominal upper bound, while BA and BER do not specify how many identities can be reliably distinguished under an explicit failure budget.
We therefore recommend reporting \ensuremath{\mathsf{IC}} together with the target identity-failure budget, transmission channel condition, mapping family, and selected mapping configuration.
Rejection and misattribution may also be reported separately for diagnosis.

\mypara{Identity-to-payload mapping is part of the deployment configuration}
Achievable identity scale depends on the watermarking pipeline, transmission channel, and identity-to-payload mapping.
Different channels may favor different mappings, making mapping selection a deployment decision.
In practical deployment, however, evaluating \IC does not require an explicit specification or analytical model of the transmission channel.
It only requires access to the practical transmission process, so that its inputs and outputs can be observed and \IC can be evaluated end-to-end under that condition.
Thus, the identity mapping should be selected for the intended deployment condition.

\mypara{Bit-level metrics are useful search signals, but not capacity guarantees}
Bit-level metrics remain useful as low-cost auxiliary information for initializing search.
In our evaluation, metric-informed initialization substantially reduces empirical validations.
The spread of per-position BER, when available, can serve as a low-cost diagnostic for nonuniform bit reliability and potential BSC-initialization mismatch.
A large spread can provide an early warning that the initialization may be less reliable, while the final \IC remains determined by end-to-end validation.

\mypara{Toward capacity-aware watermark design}
The observed gap between bit-level recovery and identity-level reliability suggests that future watermarking systems should optimize not only average BA, but also the error structure exposed to identity decoding.
Promising directions include improving reliability uniformity across payload positions, mitigating correlated errors, and jointly optimizing watermark embedding with identity coding.
\IC provides a direct evaluation target for studying these designs.

\mypara{Scope and limitations}
Our analysis focuses on multi-bit watermarking for identity attribution in image and audio.
The \IC formulation can extend to other modalities such as video and text, and to related applications such as dataset attribution or model ownership, provided the corresponding watermarking pipeline exposes identity-bearing outputs for end-to-end evaluation.
For multiple simultaneous watermarks, the current \IC formulation can characterize each payload individually, while joint attribution remains future work.

Our evaluation estimates achievable \IC within finite families of deployable mappings, including No-ECC, shortened BCH, and shortened RM codes.
Computing the unrestricted optimum over all possible codebooks and decoders remains a challenging open problem, which we leave for future exploration.
Our primary analysis considers controlled clean and Gaussian-noise channels, supplemented by JPEG, resize, MP3, and resampling as structured transmission conditions.
Broader mapping families and channels may require additional evaluation for deployment-specific \IC estimation.
Open-set attribution, which requires separate evaluation of false acceptance for unwatermarked or unregistered artifacts, also remains an important direction for future work.

\section{Related Work}
\label{sec:related_work}

\mypara{Multi-bit watermarking for provenance and attribution}
Digital watermarking embeds recoverable information into host artifacts while preserving their utility and perceptual quality.
Beyond watermark detection, multi-bit watermarking encodes payloads that can distinguish users, owners, model instances, or distribution channels.
Such identity-bearing payloads have been explored across AI-generated content, datasets, and models~\cite{fernandez2023stable,kirchenbauer2023watermark,dathathri2024scalable,sablayrolles2020radioactive,yu2021artificial,uchida2017embedding,chen2019deepmarks}.
Existing evaluations primarily report payload length and bit-level recovery metrics such as bit accuracy and bit error rate.
However, these metrics do not determine the largest identity registry that a watermarking pipeline can reliably support under a prescribed failure budget.
Our work evaluates multi-bit watermarks from this deployment-oriented perspective.

\mypara{Digital fingerprinting and traitor tracing}
Digital fingerprinting and traitor tracing assign recipient-specific watermarks or keys to distributed copies so that leaked content can be traced to registered users~\cite{chor1994tracing,boneh1998collusion,tardos2003optimal}.
This literature primarily studies adversarial redistribution, where colluding users may combine differently marked copies to evade attribution.
Our setting is complementary, focusing on closed-set identity attribution for multi-bit watermarking systems.
Attribution ambiguity under collusion attacks is beyond our scope and left for future study.

\mypara{Finite-blocklength coding and watermark-channel evaluation}
Our \IC objective is closely related to finite-blocklength channel coding, which studies the maximum code size achievable at a given blocklength and error probability under a specified channel model~\cite{shannon1948mathematical,polyanskiy2010channel}.
In watermarking systems, however, the effective channel is jointly induced by the embedder, host artifact, transformation, and decoder, and its error behavior may be non-uniform, correlated, or payload-dependent.
We operationalize \IC evaluation through end-to-end validation over deployable mapping schemes.
We further use a BER-derived binary symmetric channel as a lightweight reference model to initialize the empirical search, combining efficient idealized analysis with validation on the actual watermarking pipeline.

\section{Conclusion}
\label{sec:conclusion}

This work introduces identity capacity (\ensuremath{\mathsf{IC}}), a deployment-oriented metric for evaluating how many distinct identities a multi-bit watermark can reliably support under a target transmission condition.
As exhaustive evaluation over identity-to-payload mappings is computationally prohibitive, we develop a search-based estimation protocol with metric-informed initialization to reduce the number of end-to-end candidate evaluations.
Across eight representative audio and image watermarking methods, our results show that payload length and average bit accuracy do not reliably characterize achievable identity scale, and that mapping selection can substantially affect achievable capacity.
These findings motivate reporting \IC alongside conventional bit-level metrics when multi-bit watermarks are used for identity attribution.

\section*{Acknowledgments}

This project was supported by National Natural Science Foundation of China (No. 62402431, 62441618, U23A20296, 62402379), Zhejiang Provincial Natural Science Foundation of China (No. LZ26F020002), National Science and Technology Major Project (No. 2026ZD0128300), Zhejiang Province's ``Lingyan'' R\&D Project (No. 2025C01195), and the Fundamental Research Funds for the Central Universities (No. xzy012026027).
Min Chen was supported in part by the project CiCS of the research programme Gravitation, which is (partly) financed by the Dutch Research Council (NWO) under Grant No. 024.006.037.

{\footnotesize
\bibliographystyle{IEEEtran}
\bibliography{refs}
}

\appendices

\section{Toolkit and Demonstration Interfaces}
\label{app:toolkit}

To support reproducibility and practical adoption of our \IC evaluation framework, we release an artifact with two complementary interfaces: a lightweight demonstration interface for rough \IC estimation~\cite{icestimate} and a complete toolkit for end-to-end \IC estimation~\cite{ictoolkit}.
Both interfaces support the candidate mapping families used in our evaluation.

\mypara{Demonstration interface for rough \IC estimation}
The demonstration webpage provides a lightweight interface for obtaining a rough estimate of \IC without end-to-end candidate evaluation.
Given a watermark payload budget $L$, an average bit accuracy $\mathrm{BA}$, and a target identity-failure budget $\alpha$, it models bit transmission as an idealized \iid binary symmetric channel and identifies the largest realizable identity scale predicted to satisfy the target failure budget.
The interface evaluates the supported No-ECC, shortened BCH, and shortened RM mapping--decoder pairs and returns the largest feasible candidate.
This rough estimate enables rapid preliminary comparison across watermarking methods and mapping families, while the complete toolkit is used for end-to-end \IC estimation through the full watermarking pipeline.

The interface also reports two idealized BSC reference lines. Let $p=1-\mathrm{BA}$ denote the crossover probability. First, it finds a correction radius $t$ such that
\begin{equation}
\Pr[\operatorname{Bin}(L,p)>t]\leq \alpha,
\end{equation}
and reports the Hamming sphere-packing envelope~\cite{macwilliams1977theory}:
\begin{equation}
K_{\mathrm{Ham}}^{\mathrm{BSC}}
=
\left\lfloor
L-\log_2\sum_{\ell=0}^{t}\binom{L}{\ell}
\right\rfloor.
\end{equation}
Second, it reports the PPV normal approximation~\cite{polyanskiy2010channel}:
\begin{equation}
K_{\mathrm{PPV}}^{\mathrm{BSC}}
=
\left\lfloor
LC(p)
-
\sqrt{LV(p)}Q^{-1}(\alpha)
+
\frac{1}{2}\log_2 L
\right\rfloor,
\end{equation}
where
\begin{equation}
C(p)=1-h_2(p),
V(p)=p(1-p)
\left(
\log_2\frac{1-p}{p}
\right)^2.
\end{equation}

These references help calibrate the realizable candidate-family estimates against ideal-channel limits.

\mypara{Toolkit for end-to-end \IC estimation}
For a specified watermarking method, transmission channel, mapping family, and target failure budget, the complete toolkit constructs feasible identity-to-payload mappings and evaluates candidates selected by localized directional search.
Each visited candidate is validated through the full watermarking pipeline.
The toolkit reports the largest identity scale satisfying the reliability requirement.

\mypara{Unified abstraction for watermarking methods}
The toolkit isolates method-specific behavior behind a common abstraction. A watermarking method is characterized by its modality, payload budget, embedding operation, and decoding operation.
Candidate construction, identity encoding, channel application, identity decoding, localized search, and result reporting are shared across methods.

The released toolkit includes integrations for the eight audio and image watermarking methods evaluated in this paper, as summarized in \autoref{tab:method_survey}. Additional methods can be incorporated through the same abstraction without modifying the \IC estimation procedure.

\section{Localized Directional Search}
\label{app:localized_search}

\begin{algorithm}[t]
\caption{Localized Directional Search}
\label{alg:localized_directional_search}
\footnotesize
\begin{algorithmic}[1]
\Require Candidate family $\mathcal{F}$, initial candidate $a_{\mathrm{init}}$, payload budget $L_{\mathrm{wm}}$, failure budget $\alpha$
\Ensure Localized empirical boundary $\widehat{K}_{\mathsf{IC}}^{\mathcal{F}}(\alpha)$

\State Construct non-empty candidate groups 
\[
    \mathcal{G}_k = \left\{ a\in\mathcal{F} : \kappa_a=k, \; n_a\le L_{\mathrm{wm}} \right\}
\]
\State Let $\mathcal{K}$ be the sorted set of available identity-bit lengths, and $k_{\mathrm{init}} = \kappa_{a_{\mathrm{init}}}$.

\Statex
\Procedure{IsValid}{$k$}
    \ForAll{$a \in \mathcal{G}_k$}
        \If{$\widehat{P}_{\mathrm{fail}}^{\mathrm{emp}}(a) \le \alpha$} 
            \State \Return $\mathsf{true}$
        \EndIf
    \EndFor
    \State \Return $\mathsf{false}$
\EndProcedure
\Statex

\If{\Call{IsValid}{$k_{\mathrm{init}}$}} \Comment{Search upwards}
    \State $k^\star \gets k_{\mathrm{init}}$
    \ForAll{$k \in \mathcal{K}$ where $k > k_{\mathrm{init}}$} \Comment{ascending}
        \If{\textbf{not} \Call{IsValid}{$k$}} 
            \State \textbf{break}
        \EndIf
        \State $k^\star \gets k$
    \EndFor
    \State \Return $k^\star$
    
\Else \Comment{Search downwards}
    \ForAll{$k \in \mathcal{K}$ where $k < k_{\mathrm{init}}$} \Comment{descending}
        \If{\Call{IsValid}{$k$}} 
            \State \Return $k$
        \EndIf
    \EndFor
    \State \Return $0$
\EndIf

\end{algorithmic}
\end{algorithm}

\subsection{Detailed Search Procedure}

Localized directional search is designed to reduce the number of end-to-end evaluations required for empirical \IC estimation.
The search is performed independently within each configured mapping family.
Given a candidate family $\mathcal{F}$, we group candidates according to the number of supported identity bits:
\begin{equation}
    \mathcal{G}_k
    =
    \left\{
    a\in\mathcal{F}
    :
    \kappa_a = k,
    \;
    n_a \le L_{\mathrm{wm}}
    \right\}.
    \label{eq:appendix_candidate_group}
\end{equation}

A candidate is empirically feasible if its end-to-end identity failure probability satisfies the prescribed budget,
and a group is empirically feasible if it contains at least one feasible candidate.

Metric-informed initialization returns a candidate $a_{\mathrm{init}}$.
Localized search starts from the corresponding identity-bit length $k_{\mathrm{init}} = \kappa_{a_{\mathrm{init}}}$.
If the initial group contains at least one feasible candidate, the algorithm searches upwards to find the maximum valid identity-bit length.
Otherwise, it searches downwards to locate the first valid length.
\autoref{alg:localized_directional_search} presents the complete procedure.

Within a visited group, candidates are evaluated according to a fixed implementation order.
The ordering can affect the number of candidates evaluated within a feasible group, but does not affect the feasibility decision for a fully evaluated group.
For an infeasible group, all candidates must be evaluated before the search changes direction or terminates.

\begin{DIFnomarkup}
\begin{table*}[t]
\centering
\footnotesize
\setlength{\tabcolsep}{10pt}
\renewcommand{\arraystretch}{0.85}
\caption{
Full-pool exhaustive cross-check of localized directional search.
\emph{Pool} denotes the number of candidates in the corresponding mapping family.
\emph{Visited} denotes the number of candidates traversed by localized search.
\emph{Local.} and \emph{Exhaust.} report the identity-bit boundary returned by localized search and full-pool enumeration.
}
\label{tab:appendix_exhaustive_crosscheck}
\begin{tabular}{llrrrrrrr}
\toprule
\multirow{2}{*}{\textbf{Family}} &
\multirow{2}{*}{\textbf{Method}} &
\multirow{2}{*}{\textbf{Pool}} &
\multicolumn{3}{c}{\textbf{Clean}} &
\multicolumn{3}{c}{\textbf{Gaussian}} \\
\cmidrule(lr){4-6}
\cmidrule(lr){7-9}
&
&
&
\textbf{Visited} &
\textbf{Local.} &
\textbf{Exhaust.} &
\textbf{Visited} &
\textbf{Local.} &
\textbf{Exhaust.} \\
\midrule

\multirow{8}{*}{No-ECC}
& \AudioSeal & 16  & 1  & 16  & 16  & 4  & 15 & 15 \\
& \VoiceMark & 16  & 1  & 16  & 16  & 1  & 0  & 0 \\
& \Patchwork & 40  & 1  & 40  & 40  & 18 & 17 & 17 \\
& \FSVC      & 40  & 1  & 40  & 40  & 1  & 0  & 0 \\
& \DwtDct    & 64  & 47 & 64  & 64  & 24 & 33 & 33 \\
& \SVDChang  & 64  & 2  & 3   & 3   & 1  & 0  & 0 \\
& \HiDDeN    & 30  & 1  & 30  & 30  & 1  & 0  & 0 \\
& \TrustMark & 100 & 1  & 100 & 100 & 14 & 57 & 57 \\

\midrule

\multirow{8}{*}{BCH}
& \AudioSeal & 97   & 2   & 11 & 11 & 2   & 11 & 11 \\
& \VoiceMark & 97   & 2   & 11 & 11 & 45  & 2  & 2 \\
& \Patchwork & 564  & 1   & 34 & 34 & 98  & 17 & 17 \\
& \FSVC      & 564  & 1   & 34 & 34 & 81  & 1  & 1 \\
& \DwtDct    & 1388 & 2   & 57 & 57 & 2   & 57 & 57 \\
& \SVDChang  & 1388 & 129 & 39 & 39 & 372 & 9  & 9 \\
& \HiDDeN    & 344  & 1   & 25 & 25 & 62  & 1  & 1 \\
& \TrustMark & 2805 & 1 & 93 & 93 & 1 & 93 & 93 \\

\midrule

\multirow{2}{*}{RM}
& \AudioSeal & 473  & 5 & 11 & 11 & 5   & 11 & 11 \\
& \HiDDeN    & 2033 & 4 & 24 & 24 & 290 & 0  & 0 \\

\bottomrule
\end{tabular}
\end{table*}
\end{DIFnomarkup}

\begin{table}[t]
\centering
\footnotesize
\setlength{\tabcolsep}{5pt}
\renewcommand{\arraystretch}{0.85}
\caption{
Comparison between the radius-based estimator and the decoder-level BSC reference.
$K_{\mathsf{IC}}^{\mathrm{Rad.}}$ denotes the estimate obtained from the radius-based estimator, and
$K_{\mathsf{IC}}^{\mathrm{BSC}}$ denotes the estimate obtained by BSC reference.
}
\label{tab:code_level_approximation_capacity}
\begin{tabular}{@{}llrrrr@{}}
\toprule
\multirow{2}{*}{\textbf{Method}} &
\multirow{2}{*}{\textbf{Channel}} &
\multicolumn{2}{c}{\textbf{BCH}} &
\multicolumn{2}{c}{\textbf{RM}} \\
\cmidrule(lr){3-4}
\cmidrule(lr){5-6}
& &
\textbf{$K_{\mathsf{IC}}^{\mathrm{Rad.}}$} &
\textbf{$K_{\mathsf{IC}}^{\mathrm{BSC}}$} &
\textbf{$K_{\mathsf{IC}}^{\mathrm{Rad.}}$} &
\textbf{$K_{\mathsf{IC}}^{\mathrm{BSC}}$} \\
\midrule
\AudioSeal & Clean    & 11 & 11 & 11 & 11 \\
\VoiceMark & Clean    & 11 & 11 & 11 & 11 \\
\Patchwork & Clean    & 34 & 34 & 33 & 33 \\
\FSVC      & Clean    & 34 & 34 & 33 & 33 \\
\DwtDct    & Clean    & 57 & 57 & 57 & 57 \\
\SVDChang  & Clean    & 51 & 51 & 42 & 42 \\
\HiDDeN    & Clean    & 25 & 25 & 24 & 24 \\
\TrustMark & Clean    & 93 & 93 & 92 & 92 \\
\midrule
\AudioSeal & Gaussian & 11 & 11 & 11 & 11 \\
\VoiceMark & Gaussian & 1  & 1  & 1  & 1  \\
\Patchwork & Gaussian & 13 & 13 & 9  & 9  \\
\FSVC      & Gaussian & 1  & 1  & 2  & 2  \\
\DwtDct    & Gaussian & 57 & 57 & 57 & 57 \\
\SVDChang  & Gaussian & 18 & 18 & 9  & 9  \\
\HiDDeN    & Gaussian & 1  & 1  & 1  & 1  \\
\TrustMark & Gaussian & 93 & 93 & 92 & 92 \\
\bottomrule
\end{tabular}
\end{table}

\subsection{Scope and Limitation}

Localized directional search improves efficiency by stopping once the search encounters an infeasible group in the upward direction.
However, this stopping rule does not guarantee the globally largest feasible $k$ for an arbitrary mapping family, because empirical group feasibility need not be monotonic in the number of supported identity bits.
In particular, an infeasible group $\mathcal{G}_k$ does not imply that all groups with larger $k$ are also infeasible, so the search may in principle stop before a larger feasible group.
If strict full-pool optimality is required, candidate groups must instead be examined from the largest supported $k$ downward until a feasible group is found, evaluating each visited group until a feasible candidate is identified or the group is exhausted.
We empirically cross-check the localized search against full-pool enumeration across the evaluated candidate families and modalities in~\appref{app:cross-check}.

\section{Detailed Experimental Setup}
\label{app:experimental_setup}

\subsection{Evaluated Watermarking Methods}
\label{app:setup_methods}

We evaluate eight representative audio and image watermarking methods covering both traditional signal-processing and learning-based approaches.
For traditional methods, we use 40-bit implementations of \Patchwork~\cite{natgunanathan2017patchwork} and \FSVC~\cite{zhao2021fsvc}, a 64-bit reproduction of \DwtDct~\cite{kang2018dwt_dct_svd}, and a 64-bit \SVDChang~\cite{chang2005svd} implementation operating on grayscale $256\times256$ images.
For learning-based methods, we use the released 16-bit checkpoints of \AudioSeal~\cite{sanroman2024audioseal} and \VoiceMark~\cite{li2025voicemark}, the open-source 30-bit \HiDDeN~\cite{zhu2018hidden} checkpoint, and the 100-bit \TrustMark~\cite{bui2025trustmark} model.
For \TrustMark, we use its raw 100-bit output so that all methods use the same external identity-mapping layer.
All implementations expose recoverable bit-level outputs to the common \IC evaluation pipeline.

\begin{table*}[t]
\centering
\footnotesize
\setlength{\tabcolsep}{8pt}
\renewcommand{\arraystretch}{0.85}
\caption{
Empirical estimates of achievable \IC under structured transmission conditions.
}
\label{tab:structured_channel_ic}
\begin{tabular}{llcrrrrrl}
\toprule
\textbf{Transmission Channel} &
\textbf{Method} &
\textbf{Payload} &
\textbf{BA (\%)} &
\textbf{$\widehat K_{\mathsf{IC}}^{\mathrm{No\text{-}ECC}}$} &
\textbf{$\widehat K_{\mathsf{IC}}^{\mathrm{BCH}}$} &
\textbf{$\widehat K_{\mathsf{IC}}^{\mathrm{RM}}$} &
\textbf{Best} &
\textbf{Selected Code} \\
\midrule

\multirow{4}{*}{JPEG Q=70}
& \DwtDct    & 64  & 53.80  & 0   & 0  & 0  & 0   & -- \\
& \HiDDeN    & 30  & 50.96  & 0   & 0  & 0  & 0   & -- \\
& \SVDChang  & 64  & 70.51  & 0   & 0  & 1  & 1   & RM \\
& \TrustMark & 100 & 99.61  & 17  & 86 & 71 & 86  & BCH \\
\midrule

\multirow{4}{*}{Resize 0.75}
& \DwtDct    & 64  & 99.58  & 33  & 57 & 57 & 57  & BCH, RM \\
& \HiDDeN    & 30  & 67.71  & 0   & 1  & 0  & 1   & BCH \\
& \SVDChang  & 64  & 60.83  & 0   & 0  & 0  & 0   & -- \\
& \TrustMark & 100 & 99.95  & 100 & 93 & 92 & 100 & No-ECC \\
\midrule

\multirow{4}{*}{MP3 64 kbps}
& \AudioSeal & 16  & 100.00 & 16  & 11 & 11 & 16  & No-ECC \\
& \VoiceMark & 16  & 97.03  & 0   & 7  & 5  & 7   & BCH \\
& \Patchwork & 40  & 93.38  & 15  & 17 & 15 & 17  & BCH \\
& \FSVC      & 40  & 99.45  & 24  & 34 & 33 & 34  & BCH \\
\midrule

\multirow{4}{*}{16$\rightarrow$8$\rightarrow$16 kHz}
& \AudioSeal & 16  & 100.00 & 16 & 11 & 11 & 16 & No-ECC \\
& \VoiceMark & 16  & 76.01  & 2  & 3  & 2  & 3  & BCH \\
& \Patchwork & 40  & 99.96  & 40 & 34 & 33 & 40 & No-ECC \\
& \FSVC      & 40  & 99.93  & 40 & 34 & 33 & 40 & No-ECC \\
\bottomrule
\end{tabular}
\end{table*}

\subsection{Datasets and Channel Conditions}
\label{app:setup_datasets_channels}

For the image watermarking methods, including \DwtDct, \SVDChang, \HiDDeN, and \TrustMark, we utilize images from the validation set of the COCO dataset as watermark carriers~\cite{lin2014coco}.
For the audio watermarking methods, including \Patchwork, \FSVC, \AudioSeal, and \VoiceMark, we employ speech clips from the VCTK dataset~\cite{veaux2019vctk}.
In each experimental round, we randomly sample subsets from the datasets using a fixed seed to ensure fair and reproducible measurements.

To simulate information loss during real-world transmission, we evaluate each method under both a clean channel and an additive Gaussian noise channel.
For the image methods, Gaussian noise with a standard deviation of $\sigma=0.02$ is added to the normalized RGB pixel values, followed by clipping to maintain the valid image range.
For the audio methods, Gaussian noise is introduced to achieve a target signal-to-noise ratio (SNR) of 30 dB.
The transmission channel simulation is consistently applied after watermark embedding and prior to watermark decoding.

We additionally evaluate 4 structured transmission conditions.
JPEG compression uses quality 70, while the resize condition downsamples each image to $0.75$ of its original width and height with bicubic interpolation and then restores the original dimensions with bicubic interpolation before decoding.
For audio, MP3 compression uses a bitrate of 64 kbps, and the resampling condition downsamples 16 kHz audio to 8 kHz and then restores it to 16 kHz before decoding.

\subsection{Candidate Mapping Schemes}
\label{app:setup_mapping_schemes}

We estimate achievable \IC over a finite candidate family $\mathcal{F}$ consisting of three classes of deployable identity mapping schemes: No-ECC mappings, shortened BCH codes, and shortened Reed--Muller (RM) codes.
The latter two are error-correcting codes (ECCs).
ECCs add structured redundancy to identity bits so that the identity decoder can recover the intended codeword despite a bounded number of bit errors, at the cost of using payload positions that could otherwise carry additional identity information~\cite{macwilliams1977theory}.

\mypara{No-ECC Encodings}
In the No-ECC scheme, identity bits are embedded directly into active watermark positions, and the identity decoder succeeds only when every active position is recovered correctly.
This corresponds to a code with zero redundancy and correction radius $t=0$.
It is useful when the raw watermarking method is sufficiently reliable, because no payload bits are spent on redundancy.

\mypara{Shortened BCH Codes}
The BCH scheme uses shortened primitive narrow-sense BCH codes with hard-decision bounded-distance decoding~\cite{macwilliams1977theory}.
For a BCH candidate with parameters $(n,k,t)$, $k$ information bits identify $2^k$ registered identities, $n$ codeword bits are embedded through the watermark payload, and the decoder is guaranteed to correct up to $t$ bit errors.
Shortening allows codes derived from the same mother-code family to match different watermark payload budgets and expands the set of deployable BCH candidates considered in the capacity measurement.

\mypara{Shortened Reed--Muller Codes}
We additionally include shortened Reed--Muller (RM) codes to evaluate how the choice of code family affects achievable \IC~\cite{macwilliams1977theory,abbe2020reedmuller}.
A standard RM code is specified by an order $r$ and a variable count $m$, with block length $2^m$, dimension
$\sum_{j=0}^{r} \binom{m}{j}$,
and minimum Hamming distance $2^{m-r}$.
Because native RM block lengths are restricted to powers of two, we apply shortening to construct additional candidates that fit the payload budgets of the evaluated watermarking methods.
For each shortened candidate, we compute the resulting parameters $(n,k,t)$, where $k$ information bits identify $2^k$ identities, $n$ codeword bits are embedded, and $t$ denotes the guaranteed correction radius.
This expands the set of deployable RM candidates beyond the native block lengths.

\begin{table*}[t]
\centering
\scriptsize
\setlength{\tabcolsep}{5pt}
\renewcommand{\arraystretch}{0.85}
\caption{
Cross-channel transfer of source-selected mappings.
Each row reports the selected identity-bit length $K$ and its held-out identity-failure rates (\%) under all modality-compatible target conditions.
Bold values satisfy $\widehat P_{\mathrm{fail}}^{\mathrm{emp}}\leq5\%$.
``--'' indicates that no candidate is feasible under the corresponding source condition.}
\label{tab:cross_channel_transfer}

\begin{minipage}[t]{0.49\textwidth}
\centering
\textbf{Image Watermarks}

\vspace{2pt}
\begin{tabular}{@{}llrrrrr@{}}
\toprule
\textbf{Method} &
\textbf{Source} &
\textbf{$K$} &
\textbf{Clean} &
\textbf{Gauss.} &
\textbf{JPEG} &
\textbf{Resize} \\
\midrule

\multirow{4}{*}{\DwtDct}
& Clean    & 64 & \textbf{3.5} & 5.5 & 100.0 & 5.1 \\
& Gaussian & 57 & \textbf{2.3} & \textbf{4.3} & 100.0 & \textbf{3.4} \\
& JPEG     & -- & -- & -- & -- & -- \\
& Resize   & 57 & \textbf{2.3} & \textbf{4.0} & 100.0 & \textbf{3.7} \\
\midrule

\multirow{4}{*}{\HiDDeN}
& Clean    & 30 & \textbf{1.1} & 99.7 & 100.0 & 100.0 \\
& Gaussian & 1  & \textbf{0.0} & \textbf{3.1} & 47.8 & \textbf{2.0} \\
& JPEG     & -- & -- & -- & -- & -- \\
& Resize   & 1  & \textbf{0.0} & \textbf{3.1} & 47.8 & \textbf{2.0} \\
\midrule

\multirow{4}{*}{\SVDChang}
& Clean    & 39 & \textbf{4.3} & 54.1 & 100.0 & 100.0 \\
& Gaussian & 9  & \textbf{0.0} & \textbf{4.3} & 83.9 & 97.1 \\
& JPEG     & 1  & \textbf{0.0} & \textbf{0.0} & \textbf{2.2} & 13.5 \\
& Resize   & -- & -- & -- & -- & -- \\
\midrule

\multirow{4}{*}{\TrustMark}
& Clean    & 100 & \textbf{4.1} & 7.5 & 19.5 & \textbf{4.5} \\
& Gaussian & 93  & \textbf{0.4} & \textbf{1.5} & 8.3 & \textbf{0.6} \\
& JPEG     & 86  & \textbf{0.2} & \textbf{0.5} & \textbf{3.0} & \textbf{0.3} \\
& Resize   & 100 & \textbf{4.1} & 7.5 & 19.5 & \textbf{4.5} \\
\bottomrule
\end{tabular}
\end{minipage}
\hfill
\begin{minipage}[t]{0.49\textwidth}
\centering
\textbf{Audio Watermarks}

\vspace{2pt}
\begin{tabular}{@{}llrrrrr@{}}
\toprule
\textbf{Method} &
\textbf{Source} &
\textbf{$K$} &
\textbf{Clean} &
\textbf{Gaussian} &
\textbf{MP3} &
\textbf{Resample} \\
\midrule

\multirow{4}{*}{\AudioSeal}
& Clean    & 16 & \textbf{0.0} & \textbf{4.5} & \textbf{0.0} & \textbf{0.0} \\
& Gaussian & 15 & \textbf{0.0} & \textbf{4.5} & \textbf{0.0} & \textbf{0.0} \\
& MP3      & 16 & \textbf{0.0} & \textbf{4.5} & \textbf{0.0} & \textbf{0.0} \\
& Resample & 16 & \textbf{0.0} & \textbf{4.5} & \textbf{0.0} & \textbf{0.0} \\
\midrule

\multirow{4}{*}{\VoiceMark}
& Clean    & 16 & \textbf{0.9} & 57.2 & 19.1 & 97.8 \\
& Gaussian & 2  & \textbf{0.2} & \textbf{2.9} & \textbf{0.1} & 20.4 \\
& MP3      & 7  & \textbf{0.9} & 49.4 & 5.3 & 73.6 \\
& Resample & 3  & \textbf{0.3} & 8.3 & \textbf{0.2} & \textbf{3.4} \\
\midrule

\multirow{4}{*}{\Patchwork}
& Clean    & 40 & \textbf{0.0} & 85.7 & 89.5 & \textbf{0.6} \\
& Gaussian & 17 & \textbf{0.0} & \textbf{4.0} & \textbf{4.3} & \textbf{0.0} \\
& MP3      & 17 & \textbf{0.0} & \textbf{4.0} & \textbf{4.3} & \textbf{0.0} \\
& Resample & 40 & \textbf{0.0} & 85.7 & 89.5 & \textbf{0.6} \\
\midrule

\multirow{4}{*}{\FSVC}
& Clean    & 40 & \textbf{0.0} & 99.6 & 7.7 & \textbf{2.4} \\
& Gaussian & 1  & \textbf{0.0} & \textbf{0.2} & \textbf{0.0} & \textbf{0.0} \\
& MP3      & 34 & \textbf{0.0} & 96.5 & \textbf{2.4} & \textbf{0.0} \\
& Resample & 40 & \textbf{0.0} & 99.6 & 7.7 & \textbf{2.4} \\
\bottomrule
\end{tabular}
\end{minipage}

\end{table*}

\begin{DIFnomarkup}
\begin{table*}[t]
\centering
\caption{
Empirical failure rates and Wilson 95\% confidence intervals at the estimated end-to-end capacity boundaries.
$K=0$ indicates that no feasible identity-bit candidate exists in the corresponding mapping family.
}
\label{tab:capacity_uncertainty}
\begingroup
\footnotesize
\setlength{\tabcolsep}{8pt}
\renewcommand{\arraystretch}{0.85}
\begin{tabular}{@{}llrrlrrlrrl@{}}
\toprule
\textbf{Method} &
\textbf{Channel} &
\multicolumn{3}{c}{\textbf{No-ECC}} &
\multicolumn{3}{c}{\textbf{BCH}} &
\multicolumn{3}{c}{\textbf{RM}} \\
\cmidrule(lr){3-5}
\cmidrule(lr){6-8}
\cmidrule(lr){9-11}
&
&
\textbf{$K$} &
\textbf{$\hat P_{\rm fail}$} &
\textbf{95\% CI} &
\textbf{$K$} &
\textbf{$\hat P_{\rm fail}$} &
\textbf{95\% CI} &
\textbf{$K$} &
\textbf{$\hat P_{\rm fail}$} &
\textbf{95\% CI} \\
\midrule

\AudioSeal
& Clean
& 16 & 0.00\% & [0.00, 0.38]
& 11 & 0.00\% & [0.00, 0.38]
& 11 & 0.00\% & [0.00, 0.38] \\

\VoiceMark
& Clean
& 16 & 1.10\% & [0.62, 1.96]
& 11 & 0.60\% & [0.28, 1.30]
& 11 & 1.40\% & [0.84, 2.34] \\

\Patchwork
& Clean
& 40 & 0.10\% & [0.02, 0.56]
& 34 & 0.00\% & [0.00, 0.38]
& 33 & 0.00\% & [0.00, 0.38] \\

\FSVC
& Clean
& 40 & 0.00\% & [0.00, 0.38]
& 34 & 0.00\% & [0.00, 0.38]
& 33 & 0.00\% & [0.00, 0.38] \\

\DwtDct
& Clean
& 64 & 3.60\% & [2.61, 4.94]
& 57 & 2.30\% & [1.54, 3.43]
& 57 & 2.50\% & [1.70, 3.66] \\

\SVDChang
& Clean
& 3 & 4.40\% & [3.29, 5.86]
& 39 & 3.90\% & [2.87, 5.29]
& 35 & 4.90\% & [3.73, 6.42] \\

\HiDDeN
& Clean
& 30 & 0.50\% & [0.21, 1.17]
& 25 & 0.10\% & [0.02, 0.56]
& 24 & 0.10\% & [0.02, 0.56] \\

\TrustMark
& Clean
& 100 & 4.00\% & [2.95, 5.40]
& 93 & 0.50\% & [0.21, 1.17]
& 92 & 0.70\% & [0.34, 1.44] \\

\midrule

\AudioSeal
& Gaussian
& 15 & 4.70\% & [3.55, 6.19]
& 11 & 0.70\% & [0.34, 1.44]
& 11 & 0.40\% & [0.16, 1.02] \\

\VoiceMark
& Gaussian
& 0 & -- & --
& 2 & 3.50\% & [2.53, 4.83]
& 1 & 2.80\% & [1.94, 4.02] \\

\Patchwork
& Gaussian
& 17 & 5.00\% & [3.81, 6.53]
& 17 & 4.60\% & [3.47, 6.08]
& 16 & 4.00\% & [2.95, 5.40] \\

\FSVC
& Gaussian
& 0 & -- & --
& 1 & 0.00\% & [0.00, 0.38]
& 1 & 0.00\% & [0.00, 0.38] \\

\DwtDct
& Gaussian
& 33 & 4.90\% & [3.73, 6.42]
& 57 & 4.20\% & [3.12, 5.63]
& 57 & 4.10\% & [3.04, 5.51] \\

\SVDChang
& Gaussian
& 0 & -- & --
& 9 & 4.40\% & [3.29, 5.86]
& 7 & 2.90\% & [2.03, 4.13] \\

\HiDDeN
& Gaussian
& 0 & -- & --
& 1 & 3.40\% & [2.44, 4.71]
& 0 & -- & -- \\

\TrustMark
& Gaussian
& 57 & 4.90\% & [3.73, 6.42]
& 93 & 1.60\% & [0.99, 2.58]
& 92 & 1.20\% & [0.69, 2.09] \\

\bottomrule
\end{tabular}
\endgroup
\end{table*}
\end{DIFnomarkup}

\begin{table}[t]
\centering
\footnotesize
\setlength{\tabcolsep}{1pt}
\renewcommand{\arraystretch}{0.85}
\caption{
Wall-clock cost of metric-informed initialization and localized end-to-end search under 1,000-trial evaluation.
C. and G. denote the clean and Gaussian-noise channels.
}
\label{tab:computational_cost}
\begin{tabular}{@{}llrrrrrr@{}}
\toprule
\multirow{2}{*}{\textbf{Ch.}} &
\multirow{2}{*}{\textbf{Method}} &
\multicolumn{3}{c}{\textbf{Initialization (ms)}} &
\multicolumn{3}{c}{\textbf{Localized Search (s)}} \\
\cmidrule(lr){3-5}
\cmidrule(lr){6-8}
&
&
\textbf{No-ECC} &
\textbf{BCH} &
\textbf{RM} &
\textbf{No-ECC} &
\textbf{BCH} &
\textbf{RM} \\
\midrule

\multirow{8}{*}{C.}
& \AudioSeal & 0.015 & 0.419 & 1.358   & 152.5 & 115.6  & 181.2 \\
& \VoiceMark & 0.014 & 0.349 & 1.864   & 114.0 & 99.0   & 134.3 \\
& \Patchwork & 0.012 & 1.739 & 17.943  & 66.9  & 8.0    & 80.5 \\
& \FSVC      & 0.013 & 1.787 & 15.980  & 76.6  & 17.7   & 92.6 \\
& \DwtDct    & 0.037 & 4.846 & 54.652  & 136.5 & 349.3  & 933.3 \\
& \SVDChang  & 0.033 & 6.205 & 42.192  & 79.1  & 2218.5 & 11391.1 \\
& \HiDDeN    & 0.009 & 1.571 & 11.432  & 77.1  & 21.7   & 129.0 \\
& \TrustMark & 0.089 & 11.020 & 120.732 & 224.5 & 131.8  & 308.7 \\
\midrule

\multirow{8}{*}{G.}
& \AudioSeal & 0.014 & 0.334 & 1.883   & 152.5 & 129.6  & 206.8 \\
& \VoiceMark & 0.020 & 0.129 & 0.621   & 103.8 & 998.6  & 6570.6 \\
& \Patchwork & 0.025 & 1.080 & 4.907   & 58.7  & 512.3  & 10002.5 \\
& \FSVC      & 0.027 & 0.791 & 3.439   & 79.7  & 546.3  & 7560.0 \\
& \DwtDct    & 0.046 & 5.587 & 37.109  & 159.6 & 962.1  & 13115.6 \\
& \SVDChang  & 0.040 & 2.836 & 12.786  & 105.2 & 9971.2 & 17186.7 \\
& \HiDDeN    & 0.022 & 0.347 & 3.442   & 78.7  & 606.4  & 5484.6 \\
& \TrustMark & 0.125 & 14.623 & 115.957 & 315.1 & 221.6  & 348.1 \\

\bottomrule
\end{tabular}
\end{table}

\begin{DIFnomarkup}
\begin{table}[t]
\centering
\caption{
Wall-clock comparison of localized search and full-pool exhaustive enumeration.
}
\label{tab:exhaustive_runtime}
\begingroup
\footnotesize
\setlength{\tabcolsep}{2pt}
\renewcommand{\arraystretch}{0.85}
\begin{tabular}{lllrrrr}
\toprule
\textbf{Method} &
\textbf{Channel} &
\textbf{Family} &
\textbf{Payload} &
\textbf{Localized} &
\textbf{Exhaustive} &
\textbf{Speedup} \\
\midrule
\HiDDeN
& Clean
& BCH
& 30
& 21.7 s
& 53.3 min
& $147\times$ \\

\AudioSeal
& Clean
& RM
& 16
& 181.2 s
& 6.82 h
& $135\times$ \\
\bottomrule
\end{tabular}
\endgroup
\end{table}
\end{DIFnomarkup}

\section{Additional Experiments}
\label{app:additional_experiments}

\subsection{Exhaustive Search Cross-Check}
\label{app:cross-check}

Because localized directional search does not provide a general full-pool optimality guarantee, we empirically examine whether its stopping rule changes the estimated capacity boundary in our evaluation.
As shown in~\autoref{tab:appendix_exhaustive_crosscheck}, we exhaustively cross-check 36 settings, covering No-ECC and BCH for all eight methods and RM for \AudioSeal and \HiDDeN under both clean and Gaussian channels.
Across all 36 settings, localized search returns exactly the same point-estimate capacity boundary as full-pool enumeration, suggesting that the heuristic does not introduce a noticeable boundary shift in the tested candidate spaces.

\subsection{Radius-Estimator Bias}
\label{app:code_level_approximation_capacity}

To quantify the bias of the radius-based estimator at the candidate level, we conduct a cross-check experiment comparing its predicted failure probability with decoder-level evaluation under the same matched BSC.
For BCH and RM mappings, metric-informed initialization uses the radius-based estimator as a computationally efficient upper bound on the decoder-level failure probability.
We execute the concrete identity decoder under the matched BSC and compare the resulting $P_{\mathrm{fail}}^{\mathrm{BSC}}$ with the radius-based prediction $P_{\mathrm{fail}}^{\mathrm{pred}}$ for 32 selected BCH and RM candidates, using 1,000 decoder-level BSC trials per candidate.
Across these candidates, the mean signed difference $P_{\mathrm{fail}}^{\mathrm{pred}}-P_{\mathrm{fail}}^{\mathrm{BSC}}$ is 0.0506 percentage points, the mean absolute difference is 0.0674 percentage points, and the maximum observed difference is 0.3660 percentage points.
At the capacity level, the two procedures yield identical boundaries across all 16 evaluated method--channel settings for both BCH and RM, as shown in~\autoref{tab:code_level_approximation_capacity}.
These results indicate that the bias introduced by the radius-based estimator is small for the evaluated candidates and has little effect on the resulting capacity boundaries.

\subsection{Structured Transmission Channels}
\label{app:structured_channels}

To extend the evaluation beyond clean and Gaussian-noise channels, we additionally consider structured transformations commonly encountered in image and audio deployments.
Specifically, we evaluate all eight watermarking methods under JPEG compression with $Q=70$ and resizing by a factor of 0.75 for images, and MP3 compression at 64 kbps and 16$\rightarrow$8$\rightarrow$16 kHz resampling for audio.
We evaluate No-ECC, BCH, and RM mappings using the same protocol and 5\% identity-failure budget as in the main evaluation.

As shown in~\autoref{tab:structured_channel_ic}, both achievable \IC and the preferred mapping scheme vary across transmission channels.
For example, \TrustMark supports $K=100$ with No-ECC under resizing, but only $K=86$ with BCH under JPEG compression.
These results further show that \IC and the appropriate mapping scheme depend on the transmission channel.

\subsection{Cross-Channel Mapping Transfer}
\label{app:cross_channel_transfer}

To examine whether mappings selected under one transmission channel remain reliable under other plausible channels, we conduct a cross-channel mapping-transfer experiment.
For each source channel, we select the feasible candidate with the largest $K$ among the No-ECC, BCH, and RM candidates from the corresponding 1,000-trial capacity experiment, breaking ties by lower empirical failure rate.
We then fix the selected mapping and evaluate it under all four modality-compatible target channels using 1,000 held-out carriers.
Source channels with no feasible candidate are reported as ``--''.
For No-ECC, shorter candidates use prefixes of the sampled full-length payload, consistent with the main evaluation protocol.

As shown in~\autoref{tab:cross_channel_transfer}, among the 87 off-diagonal transfers, 50 remain reliable, and 37 exceed the empirical 5\% failure budget.
For example, the \FSVC mapping selected under the Gaussian-noise channel remains reliable under the clean, MP3, and resampling channels, whereas its clean-selected mapping fails under the Gaussian-noise and MP3 channels.
Thus, deployments requiring reliability across multiple transmission channels should evaluate these channels jointly during mapping selection.

\subsection{Computational Cost}
\label{app:computational_cost}

To quantify the practical computational cost of \IC estimation, we report wall-clock time for metric-informed initialization, localized end-to-end search, and exhaustive enumeration where feasible, together with memory usage.
As shown in~\autoref{tab:computational_cost},
metric-informed initialization averages 0.034, 3.35, and 27.89 ms for No-ECC, BCH, and RM, respectively.
Localized end-to-end search ranges from 8 s to 4.8 h across the evaluated settings, with a median of 2.6 min.
Peak host memory usage is 3.72 GiB, while peak aggregate GPU memory usage is 17.1 GiB.

We further compare localized end-to-end search with full-pool exhaustive enumeration for one method from each modality under the same 1,000-trial evaluation.
As shown in~\autoref{tab:exhaustive_runtime}, for \HiDDeN with BCH under the clean channel, localized search takes 21.7 s compared with 53.3 min for exhaustive enumeration, a $147\times$ speedup.
For \AudioSeal with RM under the clean channel, the corresponding costs are 181.2 s and 6.82 h, a $135\times$ speedup.
Thus, even for these short-payload settings, exhaustive enumeration is more than $100\times$ slower than localized search.

\subsection{Uncertainty of Empirical Capacity Estimates}
\label{app:uncertainty}

To quantify the sampling uncertainty of empirical feasibility decisions, we report Wilson 95\% confidence intervals for the empirical identity-failure rates at the estimated capacity boundaries.
As shown in~\autoref{tab:capacity_uncertainty}, several point-estimate-feasible boundaries are CI-fragile, with Wilson 95\% confidence interval upper bounds above the 5\% failure budget.
Near the 5\% failure threshold, the Wilson 95\% confidence interval has a half-width of approximately 1.3\%.
For more conservative deployment, the same protocol can require the upper confidence bound to remain below the target failure budget or increase the number of trials.

\end{document}